\documentclass[aps, prl, 10pt, twocolumn, longbibliography, superscriptaddress,footinbib,floatfix]{revtex4-2}

\usepackage[T1]{fontenc}
\usepackage{amsmath, mathtools} 
\usepackage{libertinus}
\usepackage{libertinust1math}
\usepackage{bm}                 

\usepackage{braket} 
\usepackage{bbold}

\usepackage{enumerate}
\usepackage[all]{xy} 
\usepackage{tikz}
\usetikzlibrary{quantikz2}

\usepackage{amsthm} 

\usepackage{graphics}
\graphicspath{{./figures/}} 

\usepackage[dvipsnames]{xcolor}
\definecolor{mygreen}{rgb}{0.0, 0.65, 0.31} 
\definecolor{myred}{rgb}{1.0, 0.13, 0.32} 
\definecolor{mypurple}{rgb}{0.71, 0.49, 0.86} 
\definecolor{myblue}{rgb}{0.19, 0.55, 0.91} 
\definecolor{azure}{rgb}{0.0, 0.5, 1.0} 
\definecolor{myorange}{rgb}{1.0, 0.56, 0.0} 
\definecolor{bluegray}{rgb}{0.4, 0.6, 0.8}
\definecolor{lavender(floral)}{rgb}{0.71, 0.49, 0.86}

\usepackage[normalem]{ulem} 

\usepackage[
	colorlinks=true,
	urlcolor=bluegray, 
	linkcolor=myred, 
	citecolor=myred,
	hyperindex=true,
	linktocpage=true
]{hyperref}

\makeatletter
\newcommand{\apptocfile}{atoc}
\let\apptoc@orig@appendix\appendix
\renewcommand{\appendix}{%
	\apptoc@orig@appendix
	\let\apptoc@orig@addtocontents\addtocontents
	\long\def\addtocontents##1##2{%
		\def\apptoc@ext{##1}%
		\def\apptoc@toc{toc}%
		\ifx\apptoc@ext\apptoc@toc
		\apptoc@orig@addtocontents{\apptocfile}{##2}%
		\else
		\apptoc@orig@addtocontents{##1}{##2}%
		\fi
	}%
}
\newcommand{\appendixtableofcontents}{%
	\begingroup
	\setcounter{tocdepth}{3}%
	\phantomsection
	\let\addcontentsline\@gobblethree
	\section*{Contents}%
	\pdfbookmark[1]{Appendices}{apxcontents}%
	\@starttoc{\apptocfile}%
	\endgroup
}
\makeatother

\usepackage[nameinlink, capitalise]{cleveref}
\crefname{equation}{Eq.}{Eqs.}
\Crefname{equation}{Equation}{Equations}
\crefname{figure}{Fig.}{Figs.}
\Crefname{figure}{Figure}{Figures}
\crefname{table}{Tab.}{Tables}
\Crefname{table}{Table}{Tables}
\crefname{SM}{App.}{Appendices}
\Crefname{SM}{SM}{Appendices}
\crefname{assumption}{assumption}{assumptions}
\Crefname{assumption}{Assumption}{Assumptions}
\crefname{section}{Sec.}{Secs.}
\Crefname{section}{Section}{Sections}

\allowdisplaybreaks[4] 

\def\dd{\mathrm{d}}
\def\Im{\operatorname{Im}}
\def\Re{\operatorname{Re}}

\def\tr{\operatorname{tr}}
\def\Tr{\operatorname{Tr}}

\newcommand{\mysec}[1]{\emph{\color{azure}#1.--- }}

\begin{document}
\title{Composite Fermion Zero Modes and the Topology of Fractional Chern Insulators}
\author{Xiaodong Hu}
\affiliation{Department of Materials Science and Engineering, University of Washington, Seattle, WA 98195, USA}

\author{Di Xiao}
\affiliation{Department of Materials Science and Engineering, University of Washington, Seattle, WA 98195, USA}
\affiliation{Department of Physics, University of Washington, Seattle, Washington 98195, USA}

\date{\today}

\begin{abstract}
	We develop a microscopic theory of composite fermions (CFs) in Bloch bands of \emph{arbitrary} Chern number~$C$. At long wavelengths, CFs experience a scalar potential from the electronic dispersion and the difference between the quantum metric trace and Berry curvature. When this potential is constant, which we coin as the \emph{elliptic limit}, we obtain the Atiyah--Singer index $\operatorname{Ind}(d_+)=2sp(1-C)+1$ for Jain-filling $\nu=p/(2sp+1)$ FCI states, whose positive part counts the CF zero modes under an Aharonov--Casher kernel-vanishing argument. At Laughlin fillings, a unique CF zero mode protects the conventional Hall response for $C=1$, whereas the absence of zero modes for $C\geq 2$ permits CF band inversions even in perfect ideal flat bands. For $C=0$, the $(2s+1)$-degenerate CF zero modes preclude a CF gap, whereas a localized violation of the trace condition can lift the degeneracy and isolates a CF band topologically pinned to have $\mathcal C_{\mathrm{CF}}=+1$. In two moiré graphene models at $\nu=1/3$, we explain a Hall conductivity transition from $e^2/(3h)$ to $2e^2/(3h)$ for $C=2$ FCI, and the emergence of a Laughlin-like $C=0$ FCI. The electronic ground-state subspaces constructed via HyperDet contraction achieve overlaps of $92.5\%$--$98.2\%$ with those obtained by exact diagonalization. Our theory thus links single-particle band geometry to many-body FCI Hall response through CF zero modes and provides a scalable framework for exploring FCIs beyond the Landau-level paradigm.
\end{abstract}

\maketitle

\mysec{Introduction}
Fractional Chern insulators (FCIs) are lattice realizations of the fractional quantum Hall (FQH) effect in the absence of an external magnetic field~\cite{Tang2011,Sun2011,Neupert2011,Sheng2011,Regnault2011,xiao2011interface} and have recently been observed in moiré systems~\cite{Cai2023,Zeng2023,Park2023,Xu2023,wang2025hidden,Lu2024}.
Much of our understanding of FCIs has been guided by the analogy between a flat Bloch band with Chern number $C=1$ and the lowest Landau level (LLL)~\cite{qi2011generic,parameswaran2013fractional,Roy2014,claassen2015position}. While the two share the same band topology, a Bloch band generally exhibits nonuniform quantum geometry, characterized by its Berry curvature $\Omega_{\bm k}^e$ and quantum metric $\mathcal G_{\bm k}^e$. Of particular interest are \emph{ideal} $C=1$ Chern bands~\cite{Tarnopolsky2019,Ledwith2020,WangZhengMillisCano2021,MeraOzawa2021,wang2021exact,Ledwith2023,cano2026ideal}, which saturate the trace condition $\tr\mathcal G_{\bm k}^e-\Omega_{\bm k}^e=0$ throughout the Brillouin zone. Remarkably, even when $\Omega_{\bm k}^e$ fluctuates strongly, the Bloch wavefunctions of an ideal $C=1$ band map to LLL wavefunctions up to a momentum-independent real-space envelope~\cite{Ledwith2020,wang2021exact}, guaranteeing exact Laughlin-like ground states with dimensionless Hall conductivity $\mathcal C_e\equiv\sigma_{xy}/(e^2/h)$~\cite{NiuThoulessWu1985} for short-range interactions~\cite{Ledwith2020,wang2021exact,Ledwith2023}.

The departure of Bloch bands from Landau levels, however, goes fundamentally beyond these geometric fluctuations, as Bloch bands can carry \emph{arbitrary} Chern numbers. When $C=0$ or $|C|\geq 2$, any direct correspondence with a single Landau level is lost. Yet recent experiments in twisted rhombohedral multilayer graphene have observed FCIs in higher-Chern bands~\cite{li2026fractional,Dong2025HighC}.  In addition, numerical studies have uncovered a striking, counterintuitive interplay between single-particle geometry and many-body topology~\cite{Liu2012HigherC,MollerCooper2015,SimonHarperRead2015,liu2021gate,Ledwith2022Multilayer,WangLiu2022,dong2023many,WangKlevtsovLiu2023,Sarkar2025,WangXuHighC2025,Lin2026ZeroC,Liu2026Trivial,zhou2026mixed}. At filling $\nu=1/3$, Laughlin-like FCIs with Hall response $|\mathcal C_e|=1/3$ appear in both $C=0$~\cite{Liu2026Trivial,zhou2026mixed} and $C=2$ bands~\cite{liu2021gate,Liu2026Trivial}. Furthermore, even within an exactly flat $C=2$ band satisfying the trace condition, continuously redistributing the Berry curvature can drive a topological transition from $\mathcal C_e=1/3$ to an unconventional $\mathcal C_e=2/3$ at fixed filling $\nu=1/3$~\cite{liu2021gate,Liu2026Trivial}. These observations pose a fundamental question: how do the topology and quantum geometry of a single-particle Bloch band govern the many-body topology of an FCI?

In this Letter, we address this question through the zero-mode structure of composite fermions (CFs)~\cite{Jain1989,jain1989incompressible,MurthyShankar2003}. We formulate a parameter-free dipolar projective construction directly in electron--vortex coordinates, circumventing the reference-LLL mapping that restricted earlier implementations to $|C|=1$ bands~\cite{MurthyShankar2012,Hu2024,Hu2026Preferred} (see also Refs.~\cite{Shi2024,LuSantos2024,JinShi2026,PuPengAdam2026,DingMillisZeng2026}). At Jain fillings $\nu=p/(2sp+1)$, the total Chern number $\mathcal C_{\mathrm{CF}}$ of the $p$ occupied CF bands determines the electronic Hall response $\mathcal C_e$~\cite{MollerCooper2015,KolRead1993,Sohal2018}. The central problem is therefore to understand how electronic band topology and quantum geometry constrain the emergent CF band topology.

In the long-wavelength limit, the electronic dispersion $\varepsilon_{\bm k}$ and trace defect $\mathcal T_{\bm k}^e\equiv\tr\mathcal G_{\bm k}^e-\Omega_{\bm k}^e$ generate a momentum-space scalar potential $\varepsilon_{\bm k}+\kappa\mathcal T_{\bm k}^e$ for CFs (with some interaction-driven constant $\kappa>0$).
We first consider the case in which this potential is constant, a condition we call the \emph{elliptic limit}.  In this limit, the Aharonov--Casher kernel-vanishing argument and the Atiyah--Singer index theorem~\cite{AharonovCasher1979,AtiyahSinger1963} establish three distinct regimes of CF zero-mode protection. (i) For $C=1$, a unique zero mode at each CF momentum forbids CF band inversion at Laughlin fillings $\nu=1/(2s+1)$~\cite{Jain1989,Laughlin1983}. (ii) For $C\geq2$, zero modes are absent, permitting CF band inversions even in perfect ideal flat bands, with Chern-number transfer quantized in multiples of $2sp+1$ by translation symmetry fractionalization~\cite{essin2013classifying,cheng2016translational,barkeshli2019symmetry,chen2017symmetry}. (iii) For $C=0$, a $(2sp+1)$-fold zero-mode degeneracy precludes a CF band gap in the elliptic limit. At Laughlin fillings, we prove that a pointlike trace-defect barrier induces an exact $1\oplus2s$ splitting, isolating a single CF band topologically pinned to $\mathcal C_{\mathrm{CF}}=+1$.

We demonstrate both mechanisms microscopically in moir\'e graphene at $\nu=1/3$. In the ideal $C=2$ flat band of chiral twisted double bilayer graphene (cTDBG)~\cite{Ledwith2022Multilayer,WangLiu2022}, tuning the interlayer coupling drives a threefold Dirac-cone touching enforced by translation fractionalization that transfers $\mathcal C_{\mathrm{CF}}:+1\to -2$, quantitatively explaining the $\mathcal C_e:1/3\to 2/3$ transition~\cite{liu2021gate,Liu2026Trivial}. In the $C=0$ band of intervalley-coupled twisted bilayer graphene (icTBG)~\cite{Chen2026Intervalley,Liu2026Trivial}, a sharply peaked trace defect splits the threefold degenerate zero-mode manifold into $1\oplus 2$, isolating a nearly flat lowest CF band pinned to $\mathcal C_{\mathrm{CF}}=+1$ and explaining the emergence of the $\mathcal C_e=1/3$ FCI. To examine these predictions at the physical many-body level, we construct parameter-free electronic wavefunctions via the HyperDet fusion map~\cite{Hu2024,Hu2026Preferred,Hu2026HyperDet,Lin2026Hyperdet}, which achieve overlaps with exact-diagonalization (ED) ground-state subspaces at $92.5\%$--$98.1\%$ in cTDBG and $98.2\%$ in icTBG. This quantitative support thus establishes CF zero-mode structure as a unified analytical bridge from single-particle band topology and quantum geometry to many-body fractional Hall phases across arbitrary Chern bands.

\mysec{Electron--Vortex Formulation in Generic Chern Bands}
Our starting point is the recently developed dipolar projective construction of CFs for FCIs~\cite{Hu2026Preferred}.  In this construction, a CF is formed by binding a Bloch electron to an auxiliary vortex residing in a lowest Landau level (LLL)~\cite{MurthyShankar2003,MurthyShankar2012,Hu2024,Hu2026Preferred}.
At Jain fillings $\nu=p/(2sp+1)$, the vortex carries a fractional charge $-2s\nu$ in units of the electron charge and experiences an effective magnetic field $B_\text{eff}=h/(eA^e_\text{u.c.})$, where $A^e_\text{u.c.}$ is the primitive unit-cell area of the electron lattice. It binds to a Bloch electron via the \emph{preferred-charge substitution} $\bar\rho_{e,\bm q}\to\bar\rho^P_{\bm q}=\bar\rho_{e,\bm q}-2s\nu\,\bar\rho_{v,-\bm q}$~\cite{MurthyShankar2003,Hu2026Preferred} in a band-projected electronic Hamiltonian with single-particle dispersion $\varepsilon_{\bm k}$ and interaction $V_{\bm q}$. Retaining the single-particle terms after normal ordering and neglecting residual normal-ordered CF interactions at the mean-field level~\cite{Hu2026Preferred,JinShi2026} yields the CF \emph{preferred Hamiltonian} in the enlarged space $\mathcal H_{\mathrm{CF}}=\mathcal H_e\otimes\mathcal H_v$~\cite{Hu2026Preferred,SM},
\begin{equation}\label{eq:hcf}
	h_{\mathrm{CF}}=\varepsilon_{\bm k}\otimes\mathbb1_v-s\nu\sum_{\bm q\ne\bm 0}V_{\bm q}\bigl(\bar\varrho_{e,\bm q}\otimes\bar\varrho_{v,\bm q}+\mathrm{h.c.}\bigr),
\end{equation}
where $\bar\varrho_{e,\bm q}=P_e e^{i\bm q\cdot\hat{\bm r}}P_e$ is the electronic band-projected density, and $\bar\varrho_{v,\bm q}=e^{-q^2\ell_v^2/4}e^{-i\bm q\cdot\hat{\bm R}_v}$ is the LLL-projected vortex density, with $[\hat R_{v,x},\hat R_{v,y}]=i\ell_v^2$ and $\ell_v^2=\ell_e^2/(2s\nu)$, and the effective magnetic length $\ell_e^2=A^e_\text{u.c.}/(2\pi)$.

In Refs.~\cite{Hu2024,Hu2026Preferred}, we diagonalized \cref{eq:hcf} using the CF substitution of Murthy and Shankar~\cite{MurthyShankar2003,MurthyShankar2012}, which involves mapping the electronic band onto a reference LLL~\cite{MurthyShankar2012,Hu2024} and is thus restricted to $|C| = 1$ bands. Below we show that Eq.~\eqref{eq:hcf} can be diagonalized directly in the original product space $\mathcal H_e \otimes \mathcal H_v$, enabling the treatment of electronic bands with arbitrary Chern numbers.

We note that translating a CF by a primitive lattice vector $\bm a_i$ ($i=1,2$) carries the vortex along with the electron via $t_R(\bm a_i)=t_e(\bm a_i)\otimes t_v(\bm a_i)$~\cite{Hu2024}.
Although electronic translations commute, the vortex experiences $\ell_e^2/\ell_v^2=2s\nu$ quanta of opposite auxiliary flux per unit cell. This fixes the joint CF translations to be
\begin{equation}\label{eq:cf-translation}
	t_R(\bm a_1)t_R(\bm a_2)=e^{i2\pi/(2sp+1)}t_R(\bm a_2)t_R(\bm a_1).
\end{equation}
The commuting pair $t_R((2sp+1)\bm a_1)$ and $t_R(\bm a_2)$ defines the CF Bloch momentum $\bm k_R$ in the $1/(2sp+1)$-reduced magnetic Brillouin zone $\text{BZ}_{\text{CF}}$ spanned by $\bm b_1/(2sp+1)$ and $\bm b_2$ ($\bm a_i\cdot\bm b_j=2\pi\delta_{ij}$). Meanwhile $t_R(\bm a_1)$ shifts $\bm k_R\mapsto\bm k_R+\bm b_2/(2sp+1)$ at equal energy, enforcing a $(2sp+1)$-fold spectral repetition within $\text{BZ}_{\text{CF}}$ that reflects \emph{translation symmetry fractionalization}~\cite{essin2013classifying,cheng2016translational,barkeshli2019symmetry,chen2017symmetry}.

The $(2sp+1)$-fold enlargement of the CF magnetic cell also determines the internal structure of CF states. Each magnetic cell contains $(2sp+1)A^e_{\text{u.c.}}/(2\pi\ell_v^2)=2sp$ vortex flux quanta, hence $2sp$ vortex LLL orbitals. Thus, at fixed $\bm k_R$, \emph{each CF state is a $2sp$-component spinor $\bm\psi=(\psi_1,\dots,\psi_{2sp})^{\mathsf T}$ over the electronic $\text{BZ}_e$}, whose components mix under reciprocal-lattice translations~\cite{SM}.

This internal vortex multiplicity also fixes the dimension of $h_{\mathrm{CF}}(\bm k_R)$. Counting $2sp$ components at each of the $N_{\mathrm{u.c.}}$ electronic momenta gives $N_\eta=2sp\,N_{\mathrm{u.c.}}$ dipolar basis states $\ket{\bm k_R,\alpha}$ ($\alpha=1,\dots,N_\eta$). Diagonalization yields the CF eigenstates $\ket{\psi^{\mathrm{CF}}_n(\bm k_R)}=\sum_\alpha U_{\alpha n}(\bm k_R)\ket{\bm k_R,\alpha}$. Since there are $N_{\bm k_R}=N_{\mathrm{u.c.}}/(2sp+1)=N_e/p$ distinct CF momenta, the CF filling is $\nu_{\mathrm{CF}}=N_{\mathrm{CF}}/N_{\bm k_R}=p$. Restricting $U$ to the $p$-occupied bands gives the CF Berry connection $\mathcal A^{\mathrm{CF}}=-iU^\dagger\dd U+U^\dagger\mathcal A^{(e,v)}U$, where $[\mathcal A^{(e,v)}]_{\alpha\beta}=-i\braket{\bm k_R,\alpha|\dd|\bm k_R,\beta}$ includes contributions from both the electronic Bloch band and the vortex LLL. The resulting CF Chern number $\mathcal C_{\mathrm{CF}}=\frac{1}{2\pi}\int_{\text{BZ}_{\text{CF}}}\operatorname{tr}(\dd\mathcal A^{\mathrm{CF}})$ fixes the electronic Hall response $\mathcal C_e$ via the inverse-sum rule~\cite{KolRead1993,MollerCooper2015,Sohal2018,SM},
\begin{equation}\label{eq:inverse-sum rule}
	\mathcal C_e=\Big(\mathcal C_v^{-1}+\mathcal C_{\mathrm{CF}}^{-1}\Big)^{-1}=\frac{\mathcal C_{\mathrm{CF}}}{1+2s\mathcal C_{\mathrm{CF}}},\quad \mathcal C_v=\frac{1}{2s},
\end{equation}
where $\mathcal C_v=1/2s$ is the Hall coefficient of the conjugate vortex. \Cref{eq:inverse-sum rule} was originally established within Chern--Simons field theory~\cite{KolRead1993,Sohal2018}; in the Supplemental Material (SM)~\cite{SM}, we give an alternative wavefunction-level proof using the HyperDet contraction~\cite{Hu2024,Hu2026HyperDet,Lin2026Hyperdet}. Crucially, whereas Galilean invariance in continuum FQH fluids kinematically locks $\mathcal C_{\mathrm{CF}}=\nu_{\mathrm{CF}}=p$ and $\mathcal C_e=\nu$~\cite{Kohn1961}, a zero-field lattice fixes only the background-anyon charge per unit cell~\cite{cheng2016translational,barkeshli2019symmetry,LuRanOshikawa2020,SM}, leaving $\mathcal C_{\mathrm{CF}}$ to be selected microscopically by $h_{\mathrm{CF}}$.

\begin{figure}[btp!]
	\includegraphics[width=1.0\linewidth]{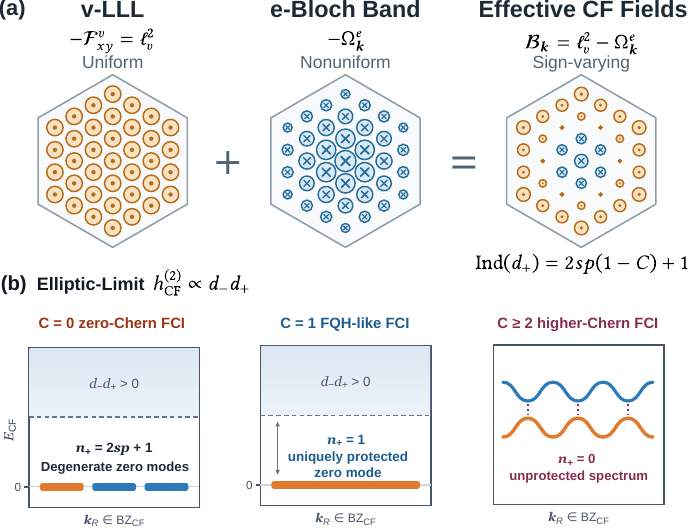}
	\caption{\textbf{Competing Momentum-Space Magnetic Fields and Elliptic-Limit CF Zero-Mode Classification.} (a) The uniform vortex-LLL Berry curvature $\ell_v^2$ (orange) and fluctuating electronic Berry curvature $-\Omega_{\bm k}^e$ (blue) generate the sign-varying effective CF net field $\mathcal B_{\bm k}=\ell_v^2-\Omega_{\bm k}^e$ over $\mathrm{BZ}_e$ whose rank-$2sp$ Atiyah--Singer index is $\operatorname{Ind}(d_+)=2sp(1-C)+1$ [\cref{eq:analytical-index}]. (b) Schematic CF spectra in the elliptic limit~\cref{eq:elliptic preferred Hamiltonian}. At Jain fillings $\nu=p/(2sp+1)$, the zero-mode count distinguishes a degenerate manifold for $C=0$, a unique protected band for $C=1$, and an unprotected positive-energy spectrum for $C\geq2$.}
 \label{fig:illustration}
\end{figure}

\mysec{Atiyah--Singer Index in the Small-$\bm q$ Elliptic Limit}
Without loss of generality, we fix the spatial orientation such that the parent electronic band satisfies $C\geq 0$, so the attached vortices carry opposite magnetic flux and $\mathcal T_{\bm k}^e=\tr\mathcal G_{\bm k}^e-\Omega_{\bm k}^e\geq 0$~\cite{parameswaran2013fractional,Roy2014}. To reveal analytically how single-particle topology and quantum geometry govern the CF spectrum, we expand~\cref{eq:hcf} to second order in $\bm q$~\cite{Hu2026Preferred,SM},
\begin{equation}\label{eq:hcf-chiral}
	h^{(2)}_{\mathrm{CF}}=\varepsilon_{\bm k}+\kappa\Big(d_- d_+ + \mathcal T_{\bm k}^e+\ell_v^2\Big),
\end{equation}
where $\kappa=\tfrac{s\nu}{2}\sum_{\bm q}V_{\bm q}e^{-q^2\ell_v^2/4}q^2>0$, and $d_\pm=d_x\pm id_y$ with $d_\pm^\dagger=d_\mp$ are chiral ladder operators built from $d_\mu=i\partial_{k_\mu}-\mathcal A_{\bm k,\mu}^e-\hat R_{v,\mu}$ obeying $[d_x,d_y]=i\mathcal B_{\bm k}$. The uniform vortex Berry curvature competes with the electronic Berry curvature, giving $\mathcal B_{\bm k}=\ell_v^2-\Omega_{\bm k}^e$~[\cref{fig:illustration}(a)].

In our defined \emph{elliptic limit}
\begin{equation}\label{eq:elliptic limit}
	\varepsilon_{\bm k}+\kappa\mathcal T_{\bm k}^e=\text{const.},
\end{equation}
which includes all ideal flat bands with $\varepsilon_{\bm k}=\mathcal T_{\bm k}^e=0$~\cite{Tarnopolsky2019,wang2021exact,cano2026ideal}, dropping all scalar terms out of~\cref{eq:hcf-chiral} leaves a neat Hamiltonian in elliptic differential operator form
\begin{equation}\label{eq:elliptic preferred Hamiltonian}
	h_{\text{CF}}^{(2)}=\kappa d_-d_+\equiv \kappa d_+^\dagger d_+.
\end{equation}
Positive semidefinite~\cref{eq:elliptic preferred Hamiltonian} reduces the number of CF zero modes at each $\bm k_R$ to simply the number of solutions to $d_+\bm\psi=0$. Denoting $n_\pm \equiv \dim\ker d_\pm$, this requires to work out $n_+$.

The sign of the spatially averaged magnetic field in~\cref{eq:elliptic preferred Hamiltonian} determines whether $d_+$ or $d_-$ can host zero modes. Crucially, although $\mathcal B_{\bm k}$ can change sign locally across $\mathrm{BZ}_e$, its average $\mathcal B_0 = A_{\mathrm{BZ}_e}^{-1}\int_{\mathrm{BZ}_e}\mathcal B_{\bm k}\,\dd^2k = \frac{2\pi}{A_{\mathrm{BZ}_e}}\bigl(1+\frac{1}{2sp}-C\bigr)$ has a definite sign fixed by parent band Chern number $C$.

We therefore can compare $\ker d_+$ and $\ker d_-$ by decomposing $\mathcal B_{\bm k}=\mathcal B_0+\nabla_{\bm k}^2\varphi_{\bm k}$ with a smooth, periodic, zero-average fluctuation $\varphi_{\bm k}$ and applying the Aharonov--Casher (AC) similarity transformation $d_\pm=e^{\mp\varphi_{\bm k}}d_\pm^{(0)}e^{\pm\varphi_{\bm k}}$~\cite{AharonovCasher1979}, which preserves kernel dimensions $n_\pm=\dim\ker d_\pm^{(0)}$ and is constrained by the uniform-field commutator $[d_+^{(0)},d_-^{(0)}]=2\mathcal B_0$, showing that \emph{at most one kernel dimension $n_+$ or $n_-$ can be nontrivial}: $n_-=0$ when $\mathcal B_0>0$ ($C\in\{0,1\}$), whereas $n_+=0$ when $\mathcal B_0<0$ ($C\geq 2$)~\cite{SM}.

Because $n_+$ and $n_-$ cannot coexist, the CF zero-mode count is directly fixed by the analytical index $\mathrm{Ind}(d_+)\equiv n_+-n_-$ of the elliptic operator~\cref{eq:elliptic preferred Hamiltonian} via $n_+=\max\{\mathrm{Ind}(d_+),\,0\}$, which according to the Atiyah--Singer (AS) index theorem~\cite{AtiyahSinger1963} equals its topological index. Since each CF state is a $2sp$-component spinor over $\text{BZ}_e$, the topological index reads
\begin{align}\label{eq:analytical-index}
	\mathrm{Ind}(d_+)
	&\overset{\text{AS}}{=}\frac{1}{2\pi}\int_{\text{BZ}_e} \operatorname{tr}_{2sp}[\mathcal B_{\bm k}\mathbb1_{2sp}] \dd^2 k = 2sp(1 - C) + 1,
\end{align}
which together with AC kernel vanishing uniquely locks
\begin{equation}\label{eq:AC-nullities}
	n_+\equiv\dim\ker d_+=
	\begin{cases}
		2sp(1-C)+1, & C\in\{0,1\},\\
		0, & C\in\mathbb Z_{\geq2},\\
	\end{cases}
\end{equation}

For ordinary FQH-like FCIs in a $C=1$ band, \cref{eq:AC-nullities} gives $n_+ = 1$ \emph{for any tuple} $(s,p)$, guaranteeing a unique zero-mode CF band of~\cref{eq:elliptic preferred Hamiltonian} pinned at zero energy across $\text{BZ}_{\text{CF}}$ and gapped from the positive-energy spectrum~[\cref{fig:illustration}(b)].
At Laughlin fillings $\nu=1/(2s+1)$, this unique zero-mode band is fully occupied. The smooth AC transformation preserves its bundle topology over $\mathrm{BZ}_{\mathrm{CF}}$, continuously connecting it to the conventional CF LLL with $\mathcal C_{\mathrm{CF}}=+1$ in the uniform-curvature limit~\cite{Hu2024,Hu2026Preferred}. This spectral isolation therefore forbids CF band inversion and protects $\mathcal C_e=1/(2s+1)$ throughout the small-$\bm q$ elliptic limit. This provides a microscopic explanation for the robustness of conventional Laughlin FCIs in ideal $C=1$ bands~\cite{shi2026effects,PuPengAdam2026,smith2026neural}. Breaking this protection at $p=1$ requires either strong deviations from the elliptic limit~\cref{eq:elliptic limit} via $\varepsilon_{\bm k}$ and $\mathcal T_{\bm k}^e$, or large-$\bm q$ form-factor contributions from the band-projected interaction. One can also resort to Jain sequence with $\nu_{\text{CF}}=p>n_+=1$, when the remaining $p-1$ occupied CF bands are forced to reside in the \emph{unprotected} positive-energy spectrum of $h_{\mathrm{CF}}^{(2)}$.

Departing from $C=1$ to higher-Chern ($C\geq 2$) or zero-Chern ($C=0$) bands alters the kernel count to $n_+\neq 1$, removing this unique-zero-mode protection even at $p=1$ via two distinct mechanisms that we now demonstrate.

\begin{figure*}[btp!]
	\includegraphics[width=\textwidth]{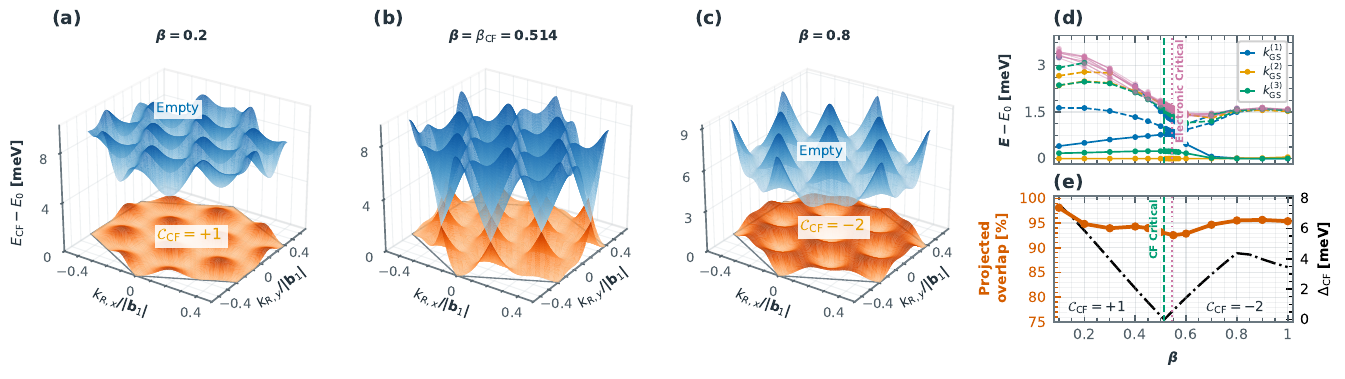}
	\caption{\textbf{CF Band Inversion (in $\text{BZ}_e$), ED Spectra, and HyperDet Ground-State Overlaps of the $C=2$ Higher-Chern FCI in cTDBG at $\nu=1/3$ under the Interlayer Coupling-$\beta$ Sweep.} (a--c) Full CF spectrum solved from~\cref{eq:hcf} on a $12\times12$ electronic mesh, showing the lowest two CF bands (orange: occupied; blue: empty) plotted over the original honeycomb $\mathrm{BZ}_e$ to display the projective magnetic crystalline symmetries, while $\text{BZ}_{\text{CF}}$ spanned by $\bm b_1/3,\bm b_2$ occupies one third of its area (within which $\mathcal C_{\mathrm{CF}}$ is computed). Tuning the interlayer coupling $\beta$ separates $\mathcal C_{\mathrm{CF}}=+1$ at $\beta=0.2$ (a) from $\mathcal C_{\mathrm{CF}}=-2$ at $\beta=0.8$ (c) across the CF critical point $\beta_{\mathrm{CF}}=0.514$ (b), where nine inequivalent Dirac touchings in $\mathrm{BZ}_e$ corresponding to three translation-fractionalization-related Dirac touchings in $\mathrm{BZ}_{\mathrm{CF}}$, transfer $\Delta\mathcal C_{\mathrm{CF}}=-3$ ($\mathcal C_{\mathrm{CF}}:+1\to -2$), explaining the exotic transition $\mathcal C_e:1/3\to2/3$~\cite{liu2021gate,Liu2026Trivial}. (d) Evolution of the twenty lowest ED levels on the tilted 24-cell torus across $\beta$, highlighting the three ground-state momentum sectors ($k_{\mathrm{GS}}^{(1)},k_{\mathrm{GS}}^{(2)},k_{\mathrm{GS}}^{(3)}$; solid: ground-state triplet, dashed: higher levels); the vertical purple dotted line marks the triplet-gap minimum at $\beta\approx0.545$. (e) Ground-state subspace RMS overlap amplitude $\mathcal O=\sqrt{\Tr(P_{\mathrm{ED}}P_{\mathrm{proj}})/3}$ with ED on the $4\times 6$ torus from the virtual-to-physical HyperDet fusion map~\cite{Hu2024,Hu2026Preferred,Hu2026HyperDet,Lin2026Hyperdet} (vermilion left axis) alongside the indirect CF gap $\Delta_{\mathrm{CF}}$ on the $12\times12$ electronic mesh (black right axis); the vertical green dashed line marks the CF Dirac touching at $\beta_{\mathrm{CF}}=0.514$.}
 \label{fig:tdbg-bands}
\end{figure*}

\mysec{Higher-Chern FCIs in cTDBG: Absence of Zero-Mode Protection, CF Band Inversion}
For any higher-Chern band ($C\geq 2$) and any $(s,p)$, the electronic Chern flux flips the vortex flux ($\mathcal B_0<0$), driving the analytical index~\cref{eq:analytical-index} negative and locking $n_+=0$ in~\cref{eq:AC-nullities}. Consequently, the lowest CF band resides in the \emph{unprotected} positive-energy spectrum of the elliptic Hamiltonian $h_{\mathrm{CF}}^{(2)}$ and is free to disperse and invert with higher CF bands as microscopic parameters are tuned, even in the strictly ideal flatband limit with $\varepsilon_{\bm k}=0$ and $\mathcal T_{\bm k}^e=0$~[\cref{fig:illustration}(b)].

We demonstrate this mechanism in the sublattice-polarized $C=2$ flat band of chiral twisted double bilayer graphene (cTDBG)~\cite{Ledwith2022Multilayer,WangLiu2022,Liu2026Trivial} at its first magic angle with bare Coulomb interaction with dielectric $\epsilon=4$ at $\nu=1/3$ when $s=p=1$ (see SM~\cite{SM} for model construction details). Tuning the dimensionless interlayer coupling $\beta$ rescales the outer-layer orbital weight relative to the twisted interface layers while preserving the band topology $C=2$, exact flatness $\varepsilon_{\bm k}=0$, and the trace condition $\mathcal T_{\bm k}^e=\tr\mathcal G_{\bm k}^e-\Omega_{\bm k}^e=0$. Because $n_+=0$ at $C=2$, the occupied lowest CF band $\nu_{\mathrm{CF}}=p=1$ lacks zero-mode protection and develops substantial dispersion despite exact electronic idealness [\cref{fig:tdbg-bands}(a--c)].

Sweeping $\beta$ drives a CF band inversion at $\beta_{\mathrm{CF}}=0.514$ [\cref{fig:tdbg-bands}(e)], where three translation-fractionalization-related Dirac cones~\cite{essin2013classifying,cheng2016translational,barkeshli2019symmetry,chen2017symmetry} touch simultaneously and transfer $\Delta\mathcal C_{\mathrm{CF}}=-3$, switching the occupied CF Chern number from $\mathcal C_{\mathrm{CF}}=+1$ at small $\beta$ to $\mathcal C_{\mathrm{CF}}=-2$ at large $\beta$. This CF topological transition directly explains the physical Hall transition $\mathcal C_e:1/3\to 2/3$ via~\cref{eq:inverse-sum rule}, which is independently confirmed by many-body charge pumping at fixed filling $\nu=1/3$~\cite{SM}, and closely tracks the ED gap minimum near $\beta\simeq 0.545$ in \cref{fig:tdbg-bands}(d). The small offset may arise from finite-size effects and the neglected residual CF interactions at mean-field level. Contracting the occupied CF orbitals with the prescribed $\nu_v=1/2$ bosonic Laughlin vortex state via the virtual-to-physical fusion map~\cite{Hu2024,Hu2026Preferred,Hu2026HyperDet,Lin2026Hyperdet} yields a rank-three projected subspace $P_{\mathrm{proj}}$ whose RMS overlap $\mathcal O=\sqrt{\Tr(P_{\mathrm{ED}}P_{\mathrm{proj}})/3}$ with the ED ground-state triplet on a $4\times6$ torus reaches $92.5\%$--$98.1\%$ across both topological regimes [\cref{fig:tdbg-bands}(e)].

\begin{figure*}[tbp!]
	\includegraphics[width=0.8\textwidth]{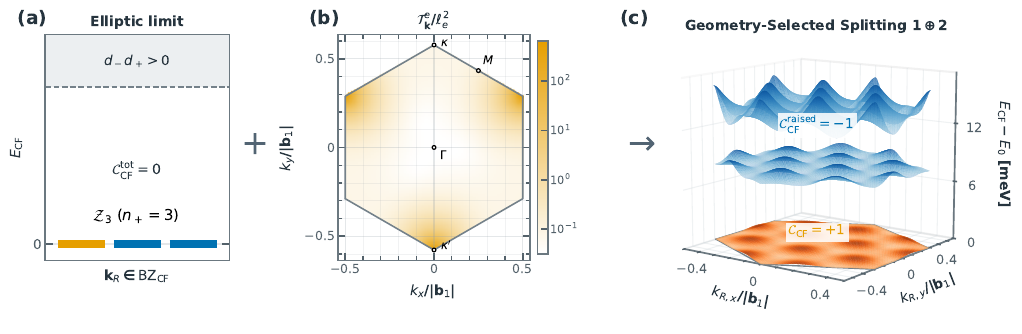}
	\caption{\textbf{Geometric Selection of the $C=0$ FCI in icTBG via $1\oplus2$ Topological Splitting.} (a) Schematic of the elliptic limit ($h_{\mathrm{CF}}^{(2)}\propto d_-d_+$): a threefold degenerate zero-mode manifold $\mathcal Z_3$ ($n_+=3$, $\mathcal C_{\mathrm{CF}}^{\mathrm{tot}}=0$; three horizontal segments at zero energy) lies below the gapped positive-energy continuum ($d_-d_+>0$). (b) Repulsive scalar-potential profile shown through the trace defect $\mathcal T_{\bm k}^e/\ell_e^2$ over $\mathrm{BZ}_e$, strongly localized at $\bm\kappa'$. (c) Three lowest microscopic icTBG CF bands displayed over $\mathrm{BZ}_e$, where $\text{BZ}_{\text{CF}}$ spanned by $\bm b_1/3,\bm b_2$ occupies one third of the area. The localized barrier splits $\mathcal Z_3$ into $1\oplus2$, isolating a nearly flat occupied band (orange) topologically pinned to $\mathcal C_{\mathrm{CF}}=+1$ below two raised empty bands (blue) carrying total Chern number $\mathcal C_{\mathrm{CF}}^{\mathrm{raised}}=-1$.}
	\label{fig:graphene}
\end{figure*}

\mysec{Zero-Chern FCIs in icTBG: $(2sp+1)$-fold Zero-Mode Degeneracy and Geometric Selection}
For a $C=0$ Bloch band, \cref{eq:analytical-index,eq:AC-nullities} yield $\mathrm{Ind}(d_+)=n_+=2sp+1$, protecting a $(2sp+1)$-fold degenerate zero-mode manifold $\mathcal Z_{2sp+1}(\bm k_R)=\ker d_+(\bm k_R)$ at each $\bm k_R$ and leaving any CF state at filling $\nu_{\mathrm{CF}}=p<2sp+1$ gapless in the exact elliptic limit~\cref{eq:elliptic limit}~[\cref{fig:illustration}(b)]. How, then, can quantum geometry realize a gapped CF state?

We consider a nearly ideal positive-curvature background whose Berry flux is canceled by a narrow negative-curvature peak at $\bm k_0$. Wherever $\Omega_{\bm k}^e<0$, the quantum-metric bound $\tr\mathcal G_{\bm k}^e\geq|\Omega_{\bm k}^e|$ implies $\mathcal T_{\bm k}^e\geq 2|\Omega_{\bm k}^e|$. This peak thus produces a repulsive barrier in momentum space.

At Laughlin fillings $\nu=1/(2s+1)$ when $p=1$, we neglect the bare dispersion and model this barrier by a point potential $\kappa\mathcal T_{\bm k}^e\approx\lambda\,\delta^{(2)}(\bm k-\bm k_0)$ ($\lambda>0$). Within $\mathcal Z_{2s+1}(\bm k_R)$, the energy of a normalized spinor $\bm\Psi_{\bm k_R}(\bm k)$ reads
\begin{equation}\label{eq:delta-potential projected Hamiltonian and energy}
	E[\bm\Psi_{\bm k_R}]=\lambda\,\|\bm\Psi_{\bm k_R}(\bm k_0)\|^2\geq 0.
\end{equation}
The zero-energy condition then requires all $2s$ components to vanish at $\bm k_0$, $\bm\Psi_{\bm k_R}(\bm k_0)=\bm 0$. We factor out this common zero directly on $\mathrm{BZ}_e$ by introducing a $\bm k_R$-independent scalar LLL zero mode $g(\bm k)$ in a \emph{uniform} momentum-space field $+\ell_e^2$ (one flux quantum) with its sole simple zero at $\bm k_0$: local holomorphicity of $d_+\bm\Psi_{\bm k_R}=0$ around $\bm k_0$ then allows every barrier-avoiding state to be written as $\bm\Psi_{\bm k_R}(\bm k)=g(\bm k)\bm\chi_{\bm k_R}(\bm k)$ with $\bm\chi_{\bm k_R}$ smooth at $\bm k_0$~\cite{SM}.

Crucially, $d_+(g\bm\chi_{\bm k_R})=g\,\tilde d_+\bm\chi_{\bm k_R}=0$ reduces the zero-energy condition to $\tilde d_+\bm\chi_{\bm k_R}=0$ for an effective elliptic operator $\tilde d_+$ with shifted curvature $\widetilde{\mathcal B}_{\bm k}=\mathcal B_{\bm k}-\ell_e^2=\ell_v^2-(\Omega_{\bm k}^e+\ell_e^2)$~\cite{SM}. The AS theorem in~\cref{eq:analytical-index} now gives
\begin{equation}\label{eq:reduced-index}
	\mathrm{Ind}(\tilde d_+)=\frac{2s}{2\pi}\int_{\mathrm{BZ}_e}\widetilde{\mathcal B}_{\bm k}\,\dd^2 k=(2s+1)-2s=1.
\end{equation}
Since the averaged field remains positive, the same AC argument leading to~\cref{eq:AC-nullities} locks $\dim\ker\tilde d_+=1$ at every $\bm k_R$, producing a $1\oplus 2s$ splitting: leaving one band at zero energy and raising the other $2s$ branches to $E>0$.

Remarkably, the same factorization also fixes the band topology. In $\widetilde{\mathcal B}_{\bm k}=\ell_v^2-(\Omega_{\bm k}^e+\ell_e^2)$, the curvature in parentheses integrates to $2\pi$. Thus $\bm\chi$ solves the earlier $C=1$ zero-mode problem with the vortex sector unchanged~\cite{SM}. Since $g(\bm k)$ is independent of $\bm k_R$, $\bm\chi$ and $g\bm\chi$ have identical transition phases across $\mathrm{BZ}_{\mathrm{CF}}$. The surviving band therefore inherits $\mathcal C_{\mathrm{CF}}=+1$, giving $\mathcal C_e=1/(2s+1)$ via~\cref{eq:inverse-sum rule}. This topology persists as long as the CF gap stays open.

We test this mechanism in the isolated $C=0$ conduction band of icTBG~\cite{Chen2026Intervalley,Liu2026Trivial} at $\nu=1/3$ when $s=p=1$, which exhibits a sharp negative Berry curvature peak at the moir\'e Brillouin-zone corner $\bm k_0=\bm\kappa'$ ($\Omega_{\bm\kappa'}^e/\ell_e^2=-3.2\times 10^2$) and a strong trace-defect barrier $\mathcal T_{\bm\kappa'}^e/\ell_e^2=6.4\times 10^2$ [\cref{fig:graphene}(b)], matching the conditions for $1\oplus 2$ splitting of $\mathcal Z_3$ [\cref{fig:graphene}(a)]. Solving the full microscopic preferred Hamiltonian~\cref{eq:hcf} retaining band dispersion $\varepsilon_{\bm k}$ and Coulomb form factors (see SM~\cite{SM} for details) confirms this prediction: two CF branches are pushed up by $7.7$~meV, isolating a nearly flat lowest CF band (bandwidth $0.14$~meV) with $\mathcal C_{\mathrm{CF}}=+1$ [\cref{fig:graphene}(c)] and yielding $\mathcal C_e=1/3$ via~\cref{eq:inverse-sum rule}. The ED-resolved depletion with $n_{\bm\kappa'}=0.0009$ on tilted 24-cell torus~\cite{SM} is also consistent with our barrier-avoidance mechanism. Fusing with the prescribed $\nu_v=1/2$ bosonic Laughlin vortex state on the $4\times 6$ torus yields an RMS overlap amplitude of $\mathcal O=98.2\%$ with the ED ground-state triplet.

\mysec{Summary}
We have established a microscopic connection between single-particle band topology and many-body fractional Hall responses via a unified analytical principle of CF zero modes. In the small-$\bm q$ elliptic limit, the electronic Chern number fixes the zero-mode multiplicity, thereby constraining how quantum geometry can reshape the occupied CF bands. At Laughlin fillings, a unique zero mode protects the conventional Hall response for $C=1$, whereas the absence of zero modes for $C\geq2$ permits geometry-driven CF band inversion. For $C=0$, departures from ideal geometry can instead be essential for opening a CF gap and selecting a topologically nontrivial band. These mechanisms explain the contrasting roles of quantum geometry in cTDBG and icTBG. Our parameter-free electron--vortex dipolar projective construction further enables scalable calculations of CF spectra and topology, providing a practical framework for exploring and diagnosing FCIs beyond the Landau-level paradigm.

\label{main:end}

\mysec{Note Added}
During the final preparation of the manuscript, we became aware of an independent study~\cite{jin2026compositefermiontheoryquantumgeometrydriven} reporting CF band structures of the two graphene models consistent with our numerical results.

\mysec{Acknowledgements}
We thank Jie Wang, Junkai Dong, Xiaohan Wan and Siddhartha Sarkar for helpful discussions. GPT 6.2 and Gemini 4 assisted with numerical implementation and language editing. The authors directed and independently verified all theoretical derivations, analytical proofs, simulation outputs, and text for scientific accuracy. This work was supported by the U.S. Department of Energy, Office of Basic Energy Sciences, Division of Materials Sciences and Engineering under Contract No. DE-AC02-76SF00515.  This research used resources at NERSC, a
DOE Office of Science User Facility, under award BES-
ERCAP0037104. Additional computing resources were
provided by the University of Washington AI Core and
Hyak supercomputer, with support from the UW Molecular
Engineering Materials Center (NSF DMR-2308979).

\mysec{Data Availability}
Data supports this research will be available upon reasonable request to the authors.

\bibliographystyle{apsrev4-2}
\bibliography{ref}

\clearpage
\appendix
\clearpage
\onecolumngrid

\setcounter{page}{1} 
\thispagestyle{empty} 
\setcounter{secnumdepth}{3} 

\counterwithin*{equation}{section}
\counterwithin*{figure}{section}
\counterwithin*{table}{section}
\setcounter{equation}{0}
\setcounter{figure}{0}
\setcounter{table}{0}
\renewcommand{\theequation}{\thesection\arabic{equation}}
\renewcommand{\thefigure}{\thesection\arabic{figure}}
\renewcommand{\thetable}{\thesection\arabic{table}}
\renewcommand{\theHequation}{appendix.\thesection.\arabic{equation}}
\renewcommand{\theHfigure}{appendix.\thesection.\arabic{figure}}
\renewcommand{\theHtable}{appendix.\thesection.\arabic{table}}
\crefalias{section}{SM}

\begin{center}
	{\large\bfseries Supplemental Material for ``Composite Fermion Zero Modes and the Topology of Fractional Chern Insulators''}\\
	\vspace{1.2em}
	{Xiaodong Hu$^{1}$ and Di Xiao$^{1,2}$}\\
	\vspace{0.6em}
	{\small\itshape $^{1}$Department of Materials Science and Engineering, University of Washington, Seattle, WA 98195, USA}\\
	{\small\itshape $^{2}$Department of Physics, University of Washington, Seattle, Washington 98195, USA}\\[0.1em]
	{\small(Dated: \today)}
	\vspace{1.5em}
\end{center}

\appendixtableofcontents 

\section{Continuum Hall Response and Lattice Filling-Enforced Constraint}
\label{app:galilean}
To see why zero-field FCIs permit unconventional Hall responses $\mathcal C_e\neq\nu$ at fixed filling, we contrast the continuum Galilean identity with the lattice filling-enforced constraint. Throughout, we fix the spatial orientation so that a filled electronic LLL has $C=+1$ and denote the carrier charge magnitude by $e>0$.

Consider a homogeneous two-dimensional electron gas with quadratic dispersion, uniform magnetic field $B$, translation-invariant interactions $U(\bm r_i-\bm r_j)$, and uniform electric field $\bm E$,
\begin{equation}\label{eq:galilean-H}
	H=\sum_{j=1}^{N_e}\frac{\bm\pi_j^2}{2m}+\sum_{i<j}U(\bm r_i-\bm r_j)-e\bm E\cdot\sum_{j=1}^{N_e}\bm r_j,\qquad\bm\Pi=\sum_{j=1}^{N_e}\bm\pi_j,\qquad\bm j=\frac{e\bm\Pi}{mA}.
\end{equation}
Internal forces cancel pairwise in the center-of-mass equation of motion~\cite{Kohn1961}, $\dot{\bm\Pi}=N_e e\bm E+\omega_c\,\varepsilon\bm\Pi$, where $\omega_c=eB/m$ and $\varepsilon(E_x,E_y)=(E_y,-E_x)$. In the uniform dc limit ($\dot{\bm\Pi}=0$) of a gapped fluid, $\bm j=(ne/B)\varepsilon\bm E$ ($n=N_e/A$), giving $\sigma_{xy}=ne/B$ and~\cite{TKNN1982,NiuThoulessWu1985}
\begin{equation}\label{eq:continuum-response}
	\mathcal C_e=\frac{\sigma_{xy}}{e^2/h}=\frac{nh}{eB}=\frac{N_e}{N_\phi}=\nu,\qquad N_\phi=\frac{eBA}{h}.
\end{equation}
This relation is purely kinematic. Applied to a homogeneous integer-filled CF fluid, it locks $\mathcal C_{\mathrm{CF}}=\nu_{\mathrm{CF}}=p$~\cite{Jain1989}, recovering $\mathcal C_e=\nu$ via \cref{eq:inverse-sum rule}.

A periodic lattice breaks Galilean invariance and lifts \cref{eq:continuum-response}. For any gapped two-dimensional lattice phase preserving $U(1)$ charge conservation and magnetic translation symmetry $t(\bm a_1)t(\bm a_2)=e^{i2\pi\phi\hat N}t(\bm a_2)t(\bm a_1)$ at external flux $\phi$ per unit cell (in units of $h/e$), a Lieb--Schultz--Mattis-type~\cite{lieb1961two} flux-insertion argument yields the \emph{filling-enforced constraints}~\cite{LuRanOshikawa2020}
\begin{equation}\label{eq:lattice-filling}
	\bar n=\mathcal C_e\phi+\frac{\theta_{F,a}}{2\pi}\pmod 1,\qquad\mathcal C_e=\frac{\theta_{F,F}}{2\pi}\pmod 1.
\end{equation}
Here $\bar n=N_e/N_{\mathrm{u.c.}}$ is the charge per primitive cell, $a$ is the background anyon bound to each unit cell, and $F$ is the unit fluxon created by threading one flux quantum $h/e$~\cite{cheng2016translational,barkeshli2019symmetry}; $\theta_{F,a}$ is the braiding of $F$ around $a$ (so $Q_b\equiv\theta_{F,a}/(2\pi)\pmod 1$ is the background-anyon charge per unit cell), and $\theta_{F,F}$ is the braiding of two fluxons. Without bulk anyons ($\theta_{F,a}=\theta_{F,F}=0\pmod{2\pi}$), \cref{eq:lattice-filling} reduces to the Diophantine relation $\bar n=\mathcal C_e\phi\pmod 1$ ($\mathcal C_e\in\mathbb Z$)~\cite{DanaAvronZak1985}, forbidding fractional-filling gapped insulators at $\phi=0$ without topological order or symmetry breaking~\cite{oshikawa2000commensurability}. At zero external field ($\phi=0$), $\mathcal C_e$ drops out of the first relation:
\begin{equation}\label{eq:zero-field-filling}
	Q_b\equiv\frac{\theta_{F,a}}{2\pi}=\nu\pmod 1,\qquad\mathcal C_e=\frac{\theta_{F,F}}{2\pi}\pmod 1.
\end{equation}
Thus $\nu$ constrains only $Q_b\pmod 1$ rather than $\mathcal C_e$ itself (likewise, the St\v{r}eda formula~\cite{Streda1982} $\mathcal C_e=(\partial\bar n/\partial\phi)_T$ fixes only the field derivative). At $\nu=1/3$ and $\phi=0$, both the conventional Laughlin-like phase ($\mathcal C_e=1/3$, $\mathcal C_{\mathrm{CF}}=+1$) and the unconventional phase ($\mathcal C_e=2/3$, $\mathcal C_{\mathrm{CF}}=-2$) satisfy \cref{eq:zero-field-filling} with shared $Q_b=1/3\pmod 1$ and distinct fluxon self-statistics $\theta_{F,F}/(2\pi)\equiv +1/3$ and $-1/3\equiv +2/3\pmod 1$; selecting $\mathcal C_{\mathrm{CF}}$ therefore depends on the microscopic CF energetics analyzed in the main text.

\section{Magnetic Translations, Translation Fractionalization, and Constituent Boundary Conditions}
\label{app:algebra}
In the direct electron--vortex representation at Jain fillings $\nu=p/(2sp+1)$ ($s,p\in\mathbb Z_{\geq 1}$), the translation algebras and boundary-phase relations follow directly from the commuting electronic crystal translations $t_e(\bm a)$ and the vortex magnetic translations $t_v(\bm a)$, without introducing a $|C|=1$ reference LLL~\cite{MurthyShankar2012,Hu2024,Hu2026Preferred}.

\subsection{Vortex magnetic translations, GMP algebra, and translation fractionalization}
Let $\bm a_1,\bm a_2$ be Bravais vectors of primitive cell area $A_{\mathrm{u.c.}}^e=\bm a_1\wedge\bm a_2$ ($\bm a\wedge\bm b\equiv a_xb_y-a_yb_x$), with dual reciprocal vectors $\bm b_1,\bm b_2$ ($\bm a_i\cdot\bm b_j=2\pi\delta_{ij}$), reference length $\ell_e^2\equiv A_{\mathrm{u.c.}}^e/(2\pi)$, and Brillouin-zone area $A_{\mathrm{BZ}_e}=2\pi/\ell_e^2$. For $N_e$ electrons on $N_{\mathrm{u.c.}}$ unit cells at $\nu=N_e/N_{\mathrm{u.c.}}=p/(2sp+1)$, the auxiliary vortex LLL carries $N_{\phi,v}=2sN_e$ flux quanta over sample area $A=N_{\mathrm{u.c.}}A_{\mathrm{u.c.}}^e$, fixing the vortex magnetic length $\ell_v^2=\frac{\ell_e^2}{2s\nu}=\frac{2sp+1}{2sp}\ell_e^2$. Equivalently, one momentum-space vortex flux quantum occupies area $A_{\mathrm{BZ}_v}\equiv 2\pi/\ell_v^2=\frac{2sp}{2sp+1}A_{\mathrm{BZ}_e}$, so each $\mathrm{BZ}_e$ encloses $\frac{2sp+1}{2sp}$ vortex flux quanta. From $[\hat R_{v,x},\hat R_{v,y}]=+i\ell_v^2$, the vortex magnetic translations $t_v(\bm a)=e^{-i\bm a\wedge\hat{\bm R}_v/\ell_v^2}$ obey
\begin{equation}\label{eq:tv-algebra}
	t_v(\bm a_1)t_v(\bm a_2)=e^{-iA_{\mathrm{u.c.}}^e/\ell_v^2}t_v(\bm a_2)t_v(\bm a_1)=e^{-4\pi i s\nu}t_v(\bm a_2)t_v(\bm a_1).
\end{equation}

Under active lattice translation by $\bm a$, $\bar\varrho_{e,\bm q}=P_e e^{i\bm q\cdot\hat{\bm r}}P_e$ acquires $e^{-i\bm q\cdot\bm a}$ while $t_v(\bm a)\bar\varrho_{v,\bm q}t_v(\bm a)^{-1}=e^{+i\bm q\cdot\bm a}\bar\varrho_{v,\bm q}$, so the joint CF translation $t_R(\bm a)=t_e(\bm a)\otimes t_v(\bm a)$ commutes with $h_{\mathrm{CF}}$ in \cref{eq:hcf}. Because $[t_e(\bm a_1),t_e(\bm a_2)]=0$ for any $C$, $t_R$ inherits the vortex projective phase alone; using $4\pi s\nu=2\pi-2\pi/(2sp+1)$ gives
\begin{equation}\label{eq:translation-products}
	t_R(\bm a_1)t_R(\bm a_2)=e^{-4\pi i s\nu}t_R(\bm a_2)t_R(\bm a_1)=e^{i\frac{2\pi}{2sp+1}}t_R(\bm a_2)t_R(\bm a_1).
\end{equation}
The commuting pair $t_R\bigl((2sp+1)\bm a_1\bigr)$ and $t_R(\bm a_2)$ defines the $(2sp+1)$-cell CF magnetic unit cell and CF Bloch momentum $\bm k_R\in\mathrm{BZ}_{\mathrm{CF}}$ spanned by $\bm b_1/(2sp+1)$ and $\bm b_2$. Since $t_R(\bm a_2)\ket{\psi_n^{\mathrm{CF}}(\bm k_R)}=e^{-i\bm k_R\cdot\bm a_2}\ket{\psi_n^{\mathrm{CF}}(\bm k_R)}$, \cref{eq:translation-products} yields
\begin{equation}\label{eq:translation-frac}
	t_R(\bm a_2)\Bigl[t_R(\bm a_1)\ket{\psi_n^{\mathrm{CF}}(\bm k_R)}\Bigr]=e^{-i\bigl(\bm k_R+\frac{\bm b_2}{2sp+1}\bigr)\cdot\bm a_2}\Bigl[t_R(\bm a_1)\ket{\psi_n^{\mathrm{CF}}(\bm k_R)}\Bigr].
\end{equation}
Because $[t_R(\bm a_1),h_{\mathrm{CF}}]=0$, $t_R(\bm a_1)$ maps eigenstates at $\bm k_R$ to degenerate eigenstates at $\bm k_R+\bm b_2/(2sp+1)$, enforcing a $(2sp+1)$-fold spectral repetition across $\mathrm{BZ}_{\mathrm{CF}}$ that manifests \emph{translation symmetry fractionalization}~\cite{essin2013classifying,cheng2016translational,barkeshli2019symmetry,chen2017symmetry}. Any generic Dirac touching at $\bm k_{R,*}\in\mathrm{BZ}_{\mathrm{CF}}$ therefore occurs simultaneously at $(2sp+1)$ momenta of identical chirality,
\begin{equation}\label{eq:Dirac-multiplet}
	\bm k_{R,*}^{(j)}=\bm k_{R,*}+\frac{j}{2sp+1}\bm b_2\pmod{\mathrm{BZ}_{\mathrm{CF}}},
	\qquad
	j=0,1,\dots,2sp,
\end{equation}
quantizing the CF Chern-number transfer across a generic gap closing to
\begin{equation}\label{eq:Chern-transfer}
	\Delta\mathcal C_{\mathrm{CF}}\in(2sp+1)\mathbb Z,
\end{equation}
which at $\nu=1/3$ ($s=p=1$) enforces $\Delta\mathcal C_{\mathrm{CF}}=-3$ ($\mathcal C_{\mathrm{CF}}:+1\to -2$) in cTDBG.

Finally, the vortex GMP density operators $\bar\varrho_{v,\bm q}^{\mathrm{GMP}}\equiv e^{-i\bm q\cdot\hat{\bm R}_v}$~\cite{GMP1986} (with $\bar\varrho_{v,\bm q}=e^{-q^2\ell_v^2/4}\bar\varrho_{v,\bm q}^{\mathrm{GMP}}$) evaluated at $\bm q=\bm b_1,\bm b_2$ satisfy
\begin{equation}\label{eq:W-commutant}
	[\bar\varrho_{v,\bm b_i}^{\mathrm{GMP}},\,t_v(\bm a_j)]=0\quad\forall\,i,j\in\{1,2\},
	\qquad
	\bar\varrho_{v,\bm b_1}^{\mathrm{GMP}}\bar\varrho_{v,\bm b_2}^{\mathrm{GMP}}=e^{-i\ell_v^2 A_{\mathrm{BZ}_e}}\bar\varrho_{v,\bm b_2}^{\mathrm{GMP}}\bar\varrho_{v,\bm b_1}^{\mathrm{GMP}}=e^{-i\frac{2\pi}{2sp}}\bar\varrho_{v,\bm b_2}^{\mathrm{GMP}}\bar\varrho_{v,\bm b_1}^{\mathrm{GMP}}.
\end{equation}
They generate the commutant of $t_R(\bm a_i)$ within each fixed-$\bm k_R$ block $\mathcal H_{\mathrm{CF}}(\bm k_R)$, with irreducible dimension $2sp$, matching
\begin{equation}\label{eq:CF-filling}
	N_\eta=\frac{\dim\mathcal H_e\times\dim\mathcal H_v}{N_{\bm k_R}}=\frac{N_{\mathrm{u.c.}}\,(2sN_e)}{N_e/p}=2sp\,N_{\mathrm{u.c.}},
\end{equation}
i.e., $2sp$ vortex components per $\bm k\in\mathrm{BZ}_e$, supplying the intertwined rank-$2sp$ boundary conditions in \cref{app:geometry-mechanism}.

\subsection{Boundary phases and numerical CF momentum cycles}
On a finite torus with sample periods $\bm L_1,\bm L_2$, define the across-sample many-body translations $\bm t_\alpha(\bm L_i)=\prod_{j=1}^{N_e} t_{\alpha,j}(\bm L_i)$ ($\alpha=e,v,R$; $i=1,2$) with twisted boundary conditions
\begin{equation}\label{eq:monodromies}
	\bm t_e(\bm L_i)\ket{\Psi^{\mathrm{phys}}}=e^{-i\phi_{e,i}}\ket{\Psi^{\mathrm{phys}}},\qquad\bm t_R(\bm L_i)\ket{\psi_{\mathrm{CF}}}=e^{-i\phi_{R,i}}\ket{\psi_{\mathrm{CF}}},\qquad\bm t_v(\bm L_i)\ket{\psi_v}=e^{+i\phi_{v,i}}\ket{\psi_v},
\end{equation}
where $+i\phi_{v,i}$ reflects the vortex's opposite charge. Applying $\bm t_e(\bm L_i)$ to $\ket{\Psi^{\mathrm{phys}}}\propto\bra{\psi_v}\psi_{\mathrm{CF}}\rangle$ via $\bm t_R(\bm L_i)=\bm t_e(\bm L_i)\otimes\bm t_v(\bm L_i)$ and $\bra{\psi_v}\bm t_v(\bm L_i)^{-1}=e^{-i\phi_{v,i}}\bra{\psi_v}$ locks the boundary phases to
\begin{equation}\label{eq:twist_sum}
	\phi_{e,i}=\phi_{R,i}+\phi_{v,i}\pmod{2\pi}.
\end{equation}
Introducing the internal phase $\bm\phi_{\mathrm{int}}\equiv\bm\phi_v-2sp\,\bm\phi_R$ (a pure boundary-phase reparametrization without cyclotron coordinates~\cite{Hu2024}) yields the unimodular transformation
\begin{equation}\label{eq:twist-cycles}
	\begin{pmatrix}
		\bm\phi_e\\
		\bm\phi_v
	\end{pmatrix}=
	\begin{pmatrix}
		2sp+1&1\\
		2sp&1
	\end{pmatrix}
	\begin{pmatrix}
		\bm\phi_R\\
		\bm\phi_{\mathrm{int}}
	\end{pmatrix},\qquad
	\begin{pmatrix}
		\bm\phi_R\\
		\bm\phi_{\mathrm{int}}
	\end{pmatrix}=
	\begin{pmatrix}
		1&-1\\
		-2sp&2sp+1
	\end{pmatrix}
	\begin{pmatrix}
		\bm\phi_e\\
		\bm\phi_v
	\end{pmatrix}.
\end{equation}
Varying $\bm\phi_R$ at fixed $\bm\phi_{\mathrm{int}}$ shifts $(\delta\bm\phi_e,\delta\bm\phi_v)=((2sp+1)\delta\bm\phi_R,\,2sp\,\delta\bm\phi_R)$, smoothly refining $\bm k_R$ over $\mathrm{BZ}_{\mathrm{CF}}$ to compute $\mathcal C_{\mathrm{CF}}$; as shown in \cref{app:pump}, this auxiliary cycle must be distinguished from the physical electromagnetic twist partition fixed by the constituent Hall responses.

\section{Fractional Hall Response via Charge Pumping and the Role of the Fusion Map}
\label{app:pump}
We now derive the inverse-sum rule \cref{eq:inverse-sum rule} at the wavefunction level from the HyperDet contraction $\bra{\psi_v}\psi_{\mathrm{CF}}\rangle$, making explicit the physical conditions required beyond the boundary-twist constraint \cref{eq:twist_sum}.

Under $\bm\phi_e=\bm\phi_R+\bm\phi_v\pmod{2\pi}$, contracting the gapped $N_e$-particle CF Slater determinant $\ket{\psi_{\mathrm{CF}}(\bm\phi_R)}$ with a gapped $\nu_v=1/(2s)$ bosonic Laughlin vortex bra $\bra{\psi_v(\bm\phi_v)}$ ($2s$-fold degenerate on the torus) yields the normalized projected state
\begin{equation}\label{eq:projection}
	\ket{\Psi^{\mathrm{phys}}(\bm\phi_v,\bm\phi_R)}=\frac{\hat L(\bm\phi_v)\ket{\psi_{\mathrm{CF}}(\bm\phi_R)}}{\sqrt{\mathcal N(\bm\phi_v,\bm\phi_R)}},\qquad\mathcal N(\bm\phi_v,\bm\phi_R)=\bra{\psi_{\mathrm{CF}}(\bm\phi_R)}\hat L(\bm\phi_v)^\dagger\hat L(\bm\phi_v)\ket{\psi_{\mathrm{CF}}(\bm\phi_R)},
\end{equation}
where $\hat L(\bm\phi_v)\equiv\mathbb1_e\otimes\bra{\psi_v(\bm\phi_v)}$ and $\mathcal A_\mu=-i\braket{\Psi|\partial_\mu\Psi}=\Im\braket{\Psi|\partial_\mu\Psi}$. The derivation rests on two physical assumptions:
\begin{enumerate}[(i)]
	\item \emph{Smooth, faithful projection:} the gapped CF and Laughlin-vortex manifolds remain smooth and linearly independent upon projection over $T_R^2\times T_v^2$ ($\mathcal N>0$, or $\det G>0$ across the $2s$-fold vortex multiplet), and stay adiabatically connected (without gap closing) to the interacting ground-state manifold of $H(\bm\phi_e)$ under physical flux threading. Physically, projecting out the auxiliary vortex neither creates wavefunction nodes nor drives a phase transition, so the projected states form a smooth manifold whose twist- and multiplet-averaged Berry curvature equals $\mathcal C_e$~\cite{NiuThoulessWu1985}.
	\item \emph{Bound-state current locking:} because each electron binds one CF to one conjugate vortex with no independent internal vortex current, adiabatic flux insertion $\dd\bm\phi_e$ drives equal electronic, CF, and conjugate-vortex Thouless pumps~\cite{Thouless1983}. This is the wavefunction counterpart of the Ioffe--Larkin series-current constraint: CFs and conjugate vortices flow in series with identical Hall currents, fixing the internal flux split $\dd\bm\phi_e=\dd\bm\phi_R+\dd\bm\phi_v$ so that no internal gauge charge accumulates.
\end{enumerate}

\paragraph{Step 1: Constituent Chern numbers and vanishing mixed curvature.}
By assumption (i), the projected states form a smooth bundle over $T_R^2\times T_v^2$. Fixing $\bm\phi_v$ and varying $\bm\phi_R\in T_R^2$, the real factor $\partial_{\phi_{R,i}}(\mathcal N^{-1/2})$ drops out of the imaginary part, leaving
\begin{equation}\label{eq:A-phys-R}
	\mathcal A^{\mathrm{phys}}_{R,i}=\Im\braket{\Psi^{\mathrm{phys}}|\partial_{\phi_{R,i}}\Psi^{\mathrm{phys}}}=\frac{1}{\mathcal N}\Im\bra{\psi_{\mathrm{CF}}(\bm\phi_R)}\hat L(\bm\phi_v)^\dagger\hat L(\bm\phi_v)\ket{\partial_{\phi_{R,i}}\psi_{\mathrm{CF}}(\bm\phi_R)}.
\end{equation}
Under any local CF gauge transformation $\ket{\psi_{\mathrm{CF}}(\bm\phi_R)}\mapsto e^{if(\bm\phi_R)}\ket{\psi_{\mathrm{CF}}(\bm\phi_R)}$, both $\mathcal A^{\mathrm{CF}}_{R,i}$ and $\mathcal A^{\mathrm{phys}}_{R,i}$ shift by $+\partial_{\phi_{R,i}}f(\bm\phi_R)$. Hence $\Delta\mathcal A_{R,i}\equiv\mathcal A^{\mathrm{phys}}_{R,i}-\mathcal A^{\mathrm{CF}}_{R,i}$ is gauge-invariant and globally smooth on $T_R^2$, and Stokes' theorem locks
\begin{equation}\label{eq:CR-equality}
	\widetilde{\mathcal C}_{\mathrm{CF}}-\mathcal C_{\mathrm{CF}}=\frac{1}{2\pi}\int_{T_R^2}\dd(\Delta\mathcal A_R)=0\quad\Longrightarrow\quad\widetilde{\mathcal C}_{\mathrm{CF}}=\mathcal C_{\mathrm{CF}}.
\end{equation}
Conversely, fixing $\bm\phi_R$ and varying $\bm\phi_v\in T_v^2$ (averaging over the $2s$-fold degenerate vortex multiplet with ket Hall coefficient $\mathcal C_v^{\mathrm{ket}}=-1/(2s)$, where $\mathcal A_v\to\frac{1}{2s}\Tr\mathcal A_v$), the vortex \emph{bra} in $\hat L(\bm\phi_v)$ shifts $\mathcal A^{\mathrm{phys}}_{v,i}$ and $\mathcal A^v_{v,i}$ with opposite signs under $\ket{\psi_v(\bm\phi_v)}\mapsto e^{ig(\bm\phi_v)}\ket{\psi_v(\bm\phi_v)}$. Thus $\Delta\mathcal A_{v,i}\equiv\mathcal A^{\mathrm{phys}}_{v,i}+\mathcal A^{v}_{v,i}$ is globally smooth on $T_v^2$, and Stokes' theorem gives
\begin{equation}\label{eq:Cv-equality}
	\widetilde{\mathcal C}_v+\mathcal C_v^{\mathrm{ket}}=\frac{1}{2\pi}\int_{T_v^2}\dd(\Delta\mathcal A_v)=0\quad\Longrightarrow\quad\widetilde{\mathcal C}_v=-\mathcal C_v^{\mathrm{ket}}=+\frac{1}{2s}\equiv\mathcal C_v.
\end{equation}
Moreover, $\mathcal A^{\mathrm{phys}}_{R,i}$ is invariant under $\bm\phi_v$-gauge transformations (hence periodic in $\bm\phi_v$), while $\mathcal A^{\mathrm{phys}}_{v,j}$ is invariant under $\bm\phi_R$-gauge transformations (hence periodic in $\bm\phi_R$). Every mixed curvature component $\mathcal F^{\mathrm{phys}}_{R_i,v_j}=\partial_{\phi_{R,i}}\mathcal A^{\mathrm{phys}}_{v,j}-\partial_{\phi_{v,j}}\mathcal A^{\mathrm{phys}}_{R,i}$ therefore integrates to zero over $S^1_{R,i}\times S^1_{v,j}$, reflecting the bundle isomorphism $\mathcal L_{\mathrm{phys}}\cong\pi_v^*\mathcal L_v^*\otimes\pi_R^*\mathcal L_{\mathrm{CF}}$ on $T_R^2\times T_v^2$.

\paragraph{Step 2: Current locking and the inverse-sum rule.}
On $T_R^2\times T_v^2$, the fusion constraint $\dd\bm\phi_e=\dd\bm\phi_R+\dd\bm\phi_v$ alone leaves the linear twist partition $\dd\bm\phi_R=\lambda_R\,\dd\bm\phi_e$, $\dd\bm\phi_v=\lambda_v\,\dd\bm\phi_e$ ($\lambda_R+\lambda_v=1$) undetermined: pulling back the product-bundle curvature with vanishing mixed Chern class along an arbitrary partition yields $\mathcal C_e(\lambda_R,\lambda_v)=\lambda_R^2\mathcal C_{\mathrm{CF}}+\lambda_v^2\mathcal C_v$. Enforcing assumptions (i) and (ii)—equal adiabatic charge pumping across the physical, CF, and conjugate-vortex sectors~\cite{Thouless1983,NiuThoulessWu1985}—locks
\begin{equation}\label{eq:pump}
	\frac{\dd Q_e}{e}=\mathcal C_e\frac{\dd\phi_e}{2\pi}=\widetilde{\mathcal C}_{\mathrm{CF}}\frac{\dd\phi_R}{2\pi}=\widetilde{\mathcal C}_v\frac{\dd\phi_v}{2\pi}.
\end{equation}
For $\mathcal C_{\mathrm{CF}}=0$, \cref{eq:pump} gives $\dd Q_e=0$ and $\mathcal C_e=0$ directly. For $\mathcal C_{\mathrm{CF}}\neq 0$, combining \cref{eq:CR-equality,eq:Cv-equality,eq:pump} with $\dd\phi_e=\dd\phi_R+\dd\phi_v$ uniquely selects $\lambda_R=\mathcal C_e/\mathcal C_{\mathrm{CF}}=1/(1+2s\mathcal C_{\mathrm{CF}})$ and $\lambda_v=\mathcal C_e/\mathcal C_v=2s\mathcal C_{\mathrm{CF}}/(1+2s\mathcal C_{\mathrm{CF}})$ (which also extremizes $\mathcal C_e(\lambda_R,\lambda_v)$), yielding \cref{eq:inverse-sum rule}:
\begin{equation}\label{eq:inverse-sum-proof}
	\mathcal C_e=\bigl(\mathcal C_v^{-1}+\mathcal C_{\mathrm{CF}}^{-1}\bigr)^{-1}=\frac{\mathcal C_{\mathrm{CF}}}{1+2s\mathcal C_{\mathrm{CF}}},\qquad\mathcal C_v=\frac{1}{2s}.
\end{equation}
As a consistency check, winding $\bm\phi_e$ by $|1+2s\mathcal C_{\mathrm{CF}}|$ periods winds $\bm\phi_R$ by $1$ period and $\bm\phi_v$ by $2s\mathcal C_{\mathrm{CF}}$ periods—an integer multiple of the $2s$-fold vortex degeneracy—so every individual constituent state returns to itself and $\lambda_R^2\mathcal C_{\mathrm{CF}}+\lambda_v^2\mathcal C_v=\mathcal C_{\mathrm{CF}}/(1+2s\mathcal C_{\mathrm{CF}})$ holds identically. While zero-twist ED overlaps alone do not prove assumptions (i) and (ii) globally, they are corroborated in both cTDBG and icTBG by our independent ED many-body charge-pumping calculations (\cref{app:tdbg,app:graphene}).

\section{Preferred-Charge Substitution and Elliptic Limit}
\label{app:preferred}

\subsection{Preferred-charge substitution in electron--vortex coordinates}
We distinguish single-particle projected density matrices $\bar\varrho_{e,\bm q}=P_e e^{i\bm q\cdot\hat{\bm r}}P_e$ from many-body operators $\bar\rho_{e,\bm q}=\sum_{j=1}^{N_e}\bar\varrho_{e,\bm q,j}$. The band-projected electronic Hamiltonian is
\begin{equation}\label{eq:electron-H}
	H=\sum_{j=1}^{N_e}h_{e,j}+\frac{1}{2}\sum_{\bm q\neq\bm 0}V_{\bm q}:\bar\rho_{e,\bm q}\bar\rho_{e,-\bm q}:,
\end{equation}
where the sum excludes the $\bm q=\bm 0$ term canceled by the positive-charge background. Restoring the one-particle electronic self-contraction before applying the preferred-charge substitution gives~\cite{Hu2026Preferred}
\begin{equation}\label{eq:restore-self}
	:\bar\rho_{e,\bm q}\bar\rho_{e,-\bm q}:\;=\bar\rho_{e,\bm q}\bar\rho_{e,-\bm q}-\sum_{j=1}^{N_e}\bar\varrho_{e,\bm q,j}\bar\varrho_{e,-\bm q,j}.
\end{equation}
We now replace the many-body densities in the first term by the preferred density operator $\bar\rho_{\bm q}^P=\sum_j\bar\varrho_{\bm q,j}^P$, whose single-particle operator in $\mathcal H_{\mathrm{CF}}=\mathcal H_e\otimes\mathcal H_v$ is~\cite{MurthyShankar2003,Hu2026Preferred}
\begin{equation}\label{eq:preferred-single-density}
	\bar\varrho_{\bm q}^P=\bar\varrho_{e,\bm q}\otimes\mathbb1_v-2s\nu\,\mathbb1_e\otimes\bar\varrho_{v,-\bm q},\qquad\bar\varrho_{v,\bm q}=P_v e^{-i\bm q\cdot\hat{\bm r}_v}P_v=e^{-q^2\ell_v^2/4}e^{-i\bm q\cdot\hat{\bm R}_v},
\end{equation}
encoding the long-wavelength CF charge $1-2s\nu$ and dipole structure~\cite{Shankar1999,Murthy2001,MurthyShankar2003}. Re-normal ordering in CF operators separates $H^P$ into a single-particle CF Hamiltonian and residual normal-ordered CF interactions:
\begin{equation}\label{eq:residual}
	H^P=\sum_{j=1}^{N_e}h_{\mathrm{CF},j}+H_{\mathrm{res}},\qquad H_{\mathrm{res}}=\frac{1}{2}\sum_{\bm q\neq\bm 0}V_{\bm q}:\bar\rho_{\bm q}^P\bar\rho_{-\bm q}^P:,
\end{equation}
with \emph{exact} single-particle operator
\begin{equation}\label{eq:normal-ordered-single}
	h_{\mathrm{CF}}=h_e\otimes\mathbb1_v+\frac{1}{2}\sum_{\bm q\neq\bm 0}V_{\bm q}\Bigl[\bar\varrho_{\bm q}^P\bar\varrho_{-\bm q}^P-\bigl(\bar\varrho_{e,\bm q}\bar\varrho_{e,-\bm q}\bigr)\otimes\mathbb1_v\Bigr].
\end{equation}

Because electronic and vortex operators act on separate tensor factors and commute, expanding \cref{eq:normal-ordered-single} leaves a constant scalar in the v--v channel ($\bar\varrho_{v,-\bm q}\bar\varrho_{v,\bm q}=e^{-q^2\ell_v^2/2}\mathbb1_v$) and an e--e self-contraction term that identically cancels the subtracted term in brackets. As a result, up to an additive constant, we get
\begin{equation}\label{eq:expanded-single}
	h_{\mathrm{CF}}=\varepsilon_{\bm k}\otimes\mathbb1_v-s\nu\sum_{\bm q\neq\bm 0}V_{\bm q}\bigl(\bar\varrho_{e,\bm q}\otimes\bar\varrho_{v,\bm q}+\mathrm{h.c.}\bigr),
\end{equation}
which is \cref{eq:hcf} of the main text. Neglecting $H_{\mathrm{res}}$ as in Refs.~\cite{Hu2026Preferred,JinShi2026}, we diagonalize \cref{eq:expanded-single} directly in the complete electron--vortex space using the exact finite-$\bm q$ form factors.

\subsection{Small-$\bm q$ expansion}
To derive \cref{eq:hcf-chiral} in our $C\geq 0$ orientation, define the cell-periodic Bloch state $\ket{u_{\bm k}}$, Berry connection $\mathcal A_{\bm k,\mu}^e=-i\braket{u_{\bm k}|\partial_{k_\mu}u_{\bm k}}$, and quantum geometric tensor
\begin{equation}\label{eq:QGT}
	\mathcal Q_{\bm k,\mu\nu}^e=\bra{\partial_{k_\mu}u_{\bm k}}\bigl(1-\ket{u_{\bm k}}\bra{u_{\bm k}}\bigr)\ket{\partial_{k_\nu}u_{\bm k}}=\mathcal G_{\bm k,\mu\nu}^e+\frac{i}{2}\epsilon_{\mu\nu}\Omega_{\bm k}^e,
\end{equation}
where $\mathcal G_{\bm k,\mu\nu}^e=\Re\mathcal Q_{\bm k,\mu\nu}^e$ is the quantum metric and $\Omega_{\bm k}^e=2\Im\mathcal Q_{\bm k,xy}^e=\partial_{k_x}\mathcal A_{\bm k,y}^e-\partial_{k_y}\mathcal A_{\bm k,x}^e$ is the Berry curvature. In the Bloch basis, the projected position operator is the covariant derivative $P_e\hat r_\mu P_e=\mathcal D_\mu\equiv i\partial_{k_\mu}-\mathcal A_{\bm k,\mu}^e$, obeying $[\mathcal D_x,\mathcal D_y]=-i\Omega_{\bm k}^e$. Inserting $P_e+(1-P_e)$ thus yields $P_e\hat r_\mu\hat r_\nu P_e=\mathcal D_\mu\mathcal D_\nu+\mathcal Q_{\bm k,\mu\nu}^e$. Expanding $\bar\varrho_{e,\bm q}=P_e e^{i\bm q\cdot\hat{\bm r}}P_e$ to second order in $\bm q$ (where $q_\mu q_\nu$ drops the antisymmetric part of $\mathcal Q_{\bm k,\mu\nu}^e$) gives
\begin{equation}\label{eq:rhoe-expand}
	\bar\varrho_{e,\bm q}=1+iq_\mu\mathcal D_\mu-\frac{1}{2}q_\mu q_\nu\bigl(\mathcal D_\mu\mathcal D_\nu+\mathcal G_{\bm k,\mu\nu}^e\bigr)+O(q^3).
\end{equation}
Multiplying \cref{eq:rhoe-expand} by $\bar\varrho_{v,\bm q}=e^{-q^2\ell_v^2/4}\bigl(1-iq_\mu\hat R_{v,\mu}-\tfrac{1}{2}q_\mu q_\nu\hat R_{v,\mu}\hat R_{v,\nu}+O(q^3)\bigr)$ and retaining the Gaussian envelope $e^{-q^2\ell_v^2/4}$ alongside an isotropic interaction $V_{\bm q}=V_q$, all $O(q)$ terms vanish upon summing over $\pm\bm q$ while the $O(q^2)$ terms combine into
\begin{equation}\label{eq:hcf-quadratic-raw}
	h_{\mathrm{CF}}^{(2)}=\varepsilon_{\bm k}+\kappa\bigl(d_x^2+d_y^2+\tr\mathcal G_{\bm k}^e\bigr),\qquad\kappa\equiv\frac{s\nu}{2}\sum_{\bm q\neq\bm 0}V_{\bm q}\,e^{-q^2\ell_v^2/4}\,q^2>0,
\end{equation}
up to a constant, where $d_\mu\equiv\mathcal D_\mu-\hat R_{v,\mu}=i\partial_{k_\mu}-\mathcal A_{\bm k,\mu}^e-\hat R_{v,\mu}$. Using $[\mathcal D_x,\mathcal D_y]=-i\Omega_{\bm k}^e$ and $[\hat R_{v,x},\hat R_{v,y}]=+i\ell_v^2$ gives the effective momentum-space magnetic field
\begin{equation}\label{eq:d-commutator}
	[d_x,d_y]=i\bigl(\ell_v^2-\Omega_{\bm k}^e\bigr)\equiv i\mathcal B_{\bm k}.
\end{equation}
Introducing the chiral ladder operators $d_\pm=d_x\pm id_y$ with $d_+^\dagger=d_-$, we have $d_-d_+=d_x^2+d_y^2+i[d_x,d_y]=d_x^2+d_y^2-\ell_v^2+\Omega_{\bm k}^e$. Substituting $d_x^2+d_y^2=d_-d_++\ell_v^2-\Omega_{\bm k}^e$ into \cref{eq:hcf-quadratic-raw} reproduces \cref{eq:hcf-chiral} of the main text:
\begin{equation}\label{eq:hcf-chiral-app}
	h_{\mathrm{CF}}^{(2)}=\varepsilon_{\bm k}+\kappa\Bigl(d_-d_++\mathcal T_{\bm k}^e+\ell_v^2\Bigr),\qquad\mathcal T_{\bm k}^e=\tr\mathcal G_{\bm k}^e-\Omega_{\bm k}^e\geq 0.
\end{equation}

For completeness, under the opposite orientation ($y\mapsto -y$, $\Omega_{\bm k}^e\mapsto -\Omega_{\bm k}^e$, $[\hat R_{v,x},\hat R_{v,y}]=+i\ell_v^2\mapsto -i\ell_v^2$) with $c^2\equiv 2s\nu$, $A_\mu^{\mathrm{ref}}=-\mathcal A_{\bm k,\mu}^e$, $\mathcal D=\tfrac{1}{2}(\mathcal D_x-i\mathcal D_y)$, $\bar{\mathcal D}=\tfrac{1}{2}(\mathcal D_x+i\mathcal D_y)$, $z_v=\hat R_{v,x}+i\hat R_{v,y}$, and $\hat{\bar z}_v=\hat R_{v,x}-i\hat R_{v,y}$, the coefficient $\kappa$ matches $\frac{\hbar^2}{2m_*\ell_e^2\ell_v^2}=\frac{c^2}{4}\sum_{\bm q}V_{\bm q}q^2e^{-\lambda^2q^2}$ with microscopic regulator $\lambda=\ell_v/2$, and $d_-\leftrightarrow d_+$ maps
\begin{equation}\label{eq:ref58-equivalence}
	d_-d_++\bigl(\tr\mathcal G_{\bm k}^e-\Omega_{\bm k}^e\bigr)+\ell_v^2\;\longleftrightarrow\;d_+d_-+\bigl(\tr\mathcal G_{\bm k}^e+\Omega_{\bm k}^e\bigr)+\ell_v^2=\bigl(2\bar{\mathcal D}-z_v\bigr)\bigl(2\mathcal D-\hat{\bar z}_v\bigr)+\bigl(\tr\mathcal G_{\bm k}^e+\Omega_{\bm k}^e\bigr)+\ell_v^2,
\end{equation}
recovering Eq.~(9) of Ref.~\cite{Hu2026Preferred} up to the retained positive constant $\kappa\ell_v^2$.

\section{Atiyah--Singer Index, Unfolded Cover Torus, and Zero-Chern $1\oplus 2sp$ Splitting}
\label{app:geometry-mechanism}

\subsection{Scalar zero-mode counting, rank-$2sp$ index, and the unfolded cover-torus picture}
Consider first a single-component (scalar) chiral operator $d_+=d_x+id_y$ ($d_+^\dagger=d_-$) acting on smooth sections $f(\bm k)$ over a compact momentum-space torus $T^2$ of area $A_{T^2}$, with commutator $[d_x,d_y]=i\mathcal B_{\bm k}$ enclosing an \emph{integer} net flux $\Phi=\frac{1}{2\pi}\int_{T^2}\mathcal B_{\bm k}\,\dd^2k\in\mathbb Z$. Decomposing the smooth periodic field into its spatial average and a zero-average fluctuation,
\begin{equation}\label{eq:B-decomp}
	\mathcal B_{\bm k}=\mathcal B_0+\nabla_{\bm k}^2\varphi_{\bm k},\qquad\mathcal B_0=\frac{2\pi\Phi}{A_{T^2}},
\end{equation}
and choosing Coulomb gauge $\delta\mathcal A_\mu=-\epsilon_{\mu\nu}\partial_{k_\nu}\varphi_{\bm k}$ for the fluctuating vector potential, the Aharonov--Casher (AC) similarity transformation~\cite{AharonovCasher1979} relates $d_\pm$ to its uniform-field counterpart $d_\pm^{(0)}\equiv d_\pm(\mathcal B_0)$ via
\begin{equation}\label{eq:AC-sim}
	d_+(\mathcal B_{\bm k})=e^{-\varphi_{\bm k}}d_+^{(0)}e^{\varphi_{\bm k}},\qquad d_-(\mathcal B_{\bm k})=e^{\varphi_{\bm k}}d_-^{(0)}e^{-\varphi_{\bm k}}.
\end{equation}
Because $e^{\pm\varphi_{\bm k}}$ is smooth, strictly positive, and periodic on $T^2$, the map $f^{(0)}\mapsto e^{\mp\varphi_{\bm k}}f^{(0)}$ is a linear bijection $\ker d_\pm^{(0)}\xrightarrow{\simeq}\ker d_\pm(\mathcal B_{\bm k})$ preserving magnetic boundary conditions; hence $n_\pm\equiv\dim\ker d_\pm=\dim\ker d_\pm^{(0)}$ (although this nonunitary rescaling alters positive-energy levels). In the uniform field $\mathcal B_0$, taking the expectation value of $[d_+^{(0)},d_-^{(0)}]=2\mathcal B_0$ yields the exact norm identity
\begin{equation}\label{eq:AC-vanishing}
	\bigl\|d_-^{(0)}f^{(0)}\bigr\|^2-\bigl\|d_+^{(0)}f^{(0)}\bigr\|^2=2\mathcal B_0\bigl\|f^{(0)}\bigr\|^2,
\end{equation}
forbidding $\ker d_+$ and $\ker d_-$ from coexisting: $\Phi>0$ ($\mathcal B_0>0$) forces $n_-=0$, whereas $\Phi<0$ ($\mathcal B_0<0$) forces $n_+=0$. Together with the scalar Atiyah--Singer (AS) index (uniform-field LLL degeneracy)~\cite{AtiyahSinger1963} $\mathrm{Ind}(d_+)\equiv n_+-n_-=\Phi$, this uniquely locks $n_+=\max(\Phi,0)$.

In the CF problem \cref{eq:hcf-chiral}, $\mathcal B_{\bm k}=\ell_v^2-\Omega_{\bm k}^e$ combines two momentum-space magnetic fields with distinct natural periodicities. The electronic Berry curvature $\Omega_{\bm k}^e$ is periodic on $\mathrm{BZ}_e$ (area $A_{\mathrm{BZ}_e}=2\pi/\ell_e^2$) and encloses integer flux $C\in\mathbb Z$. By contrast, the uniform vortex curvature $-\mathcal F_{xy}^v=+\ell_v^2=\frac{2sp+1}{2sp}\ell_e^2$ encloses one momentum-space flux quantum per area $A_{\mathrm{BZ}_v}=2\pi/\ell_v^2=\frac{2sp}{2sp+1}A_{\mathrm{BZ}_e}$, so a single $\mathrm{BZ}_e$ encloses $\frac{2sp+1}{2sp}$ vortex flux quanta and non-integer net flux
\begin{equation}\label{eq:alpha-k}
	\alpha_k=\frac{1}{2\pi}\int_{\mathrm{BZ}_e}\bigl(\ell_v^2-\Omega_{\bm k}^e\bigr)\,\dd^2k=\frac{\ell_v^2 A_{\mathrm{BZ}_e}}{2\pi}-C=1+\frac{1}{2sp}-C\notin\mathbb Z.
\end{equation}
No single-component scalar section can therefore obey magnetic boundary conditions on $\mathrm{BZ}_e$. However, because $2sp\,A_{\mathrm{BZ}_e}=(2sp+1)\,A_{\mathrm{BZ}_v}$ and $\gcd(2sp,2sp+1)=1$, the minimal common commensurate momentum-space torus along $\bm b_1$ enclosing integer numbers of both electronic and vortex flux quanta is the $2sp$-fold cover torus $\widetilde{\mathrm{BZ}}_e=(2sp\,\bm b_1,\bm b_2)$, which contains $2sp$ copies of $\mathrm{BZ}_e$ and $2sp+1$ vortex flux quanta, for integer total flux $\Phi_{\mathrm{tot}}=(2sp+1)-2sp\,C=2sp(1-C)+1$.

This commensurability admits two equivalent formulations:
\begin{enumerate}[(1)]
	\item \emph{Rank-$2sp$ spinor on $\mathrm{BZ}_e$ (main-text route).} By \cref{eq:W-commutant}, the vortex GMP commutant forces every fixed-$\bm k_R$ eigenstate to be a $2sp$-component spinor. Relabeling the components of $\bm\psi=(\psi_1,\dots,\psi_{2sp})^{\mathsf T}$ by $\sigma\in\{0,\dots,2sp-1\}\pmod{2sp}$, write $\bm k=u\bm b_1+v\bm b_2$ ($u,v\in[0,1)$) and $\omega\equiv e^{2\pi i/(2sp)}$, with clock and shift matrices
		\begin{equation}\label{eq:GMP-XZ}
			Z=\mathrm{diag}\bigl(1,\omega,\dots,\omega^{2sp-1}\bigr),\qquad(X\bm\psi)_\sigma=\psi_{\sigma-1\pmod{2sp}},\qquad X Z=\omega^{-1}Z X.
		\end{equation}
		In uniform field $\mathcal B_0=(2\pi/A_{\mathrm{BZ}_e})\alpha_k$, the Landau-gauge covariant derivatives $\Pi_u=i\partial_u$, $\Pi_v=i\partial_v+2\pi\alpha_k u$ ($[\Pi_u,\Pi_v]=2\pi i\alpha_k$) act on sections obeying
		\begin{equation}\label{eq:rank-2sp-bc}
			\bm\psi(u+1,v)=e^{i\gamma_u}e^{2\pi i\alpha_k v}X\,\bm\psi(u,v),\qquad\bm\psi(u,v+1)=e^{i\gamma_v}Z\,\bm\psi(u,v),
		\end{equation}
		where $(\gamma_u,\gamma_v)$ are fixed by $\bm k_R$ and electronic boundary phases; corner compatibility holds since $e^{2\pi i\alpha_k}X Z=\omega(\omega^{-1}Z X)=Z X$. The determinant transition function $\det(e^{2\pi i\alpha_k v}X)=e^{2\pi i(2sp\,\alpha_k)v}\det X$ has integer winding degree $2sp\,\alpha_k$, so the AS index theorem~\cite{AtiyahSinger1963} yields \cref{eq:analytical-index} of the main text:
		\begin{equation}\label{eq:analytical-index-app}
			\mathrm{Ind}(d_+)\equiv n_+-n_-=\frac{1}{2\pi}\int_{\mathrm{BZ}_e}\tr_{2sp}\bigl[\mathcal B_{\bm k}\mathbb1_{2sp}\bigr]\,\dd^2k=2sp\,\alpha_k=2sp(1-C)+1,
		\end{equation}
		a fixed-$\bm k_R$ differential-operator index on $\mathrm{BZ}_e$ distinct from the CF Chern number $\mathcal C_{\mathrm{CF}}$ on $\mathrm{BZ}_{\mathrm{CF}}$. Since \cref{eq:AC-sim,eq:AC-vanishing} apply componentwise to $\bm\psi$ with $\mathcal B_0>0$ for $C\in\{0,1\}$ and $\mathcal B_0<0$ for $C\geq 2$ ($1+\frac{1}{2sp}-C\leq\frac{1}{2sp}-1<0$), combining them with \cref{eq:analytical-index-app} proves \cref{eq:AC-nullities}:
		\begin{equation}\label{eq:AC-nullities-app}
			(n_+,n_-)=
			\begin{cases}
				\bigl(2sp(1-C)+1,\,0\bigr), & C\in\{0,1\}\;\;(\mathcal B_0>0),\\
				\bigl(0,\,2sp(C-1)-1\bigr), & C\in\mathbb Z_{\geq 2}\;\;(\mathcal B_0<0).
			\end{cases}
		\end{equation}
	\item \emph{Scalar unfolding onto $\widetilde{\mathrm{BZ}}_e$ (cover-torus route).} Explicitly, for $u=\tilde u+m$ with $\tilde u\in[0,1)$ and $m\in\{0,\dots,2sp-1\}$, defining
		\begin{equation}\label{eq:unfolding}
			f(\tilde u+m,v)\equiv e^{im\gamma_u}e^{2\pi i\alpha_k m v}\,\psi^{(0)}_{-m\pmod{2sp}}(\tilde u,v)
		\end{equation}
		unfolds $\bm\psi^{(0)}$ bijectively into a smooth scalar wavefunction $f$ across every seam $\tilde u\to 1^-$ on $\widetilde{\mathrm{BZ}}_e=(2sp\,\bm b_1,\bm b_2)$, obeying the scalar magnetic boundary conditions
		\begin{equation}\label{eq:cover-bc}
			f(u+2sp,v)=e^{i(2sp)\gamma_u}e^{2\pi i(2sp\,\alpha_k)v}f(u,v),\qquad f(u,v+1)=e^{i\gamma_v}f(u,v),
		\end{equation}
		with integer total flux $\Phi_{\mathrm{tot}}=2sp\,\alpha_k=2sp(1-C)+1$. Applying the scalar logic chain directly to $f$ on $\widetilde{\mathrm{BZ}}_e$ immediately recovers \cref{eq:AC-nullities-app}.
\end{enumerate}

\subsection{Zero-Chern $1\oplus 2sp$ splitting, topological pinning to $\mathcal C_{\mathrm{CF}}=+1$, and stability}
\label{app:point-splitting}
For a $C=0$ band at $\nu=p/(2sp+1)$, \cref{eq:AC-nullities-app} yields $n_+=2sp+1$, protecting a smooth rank-$(2sp+1)$ zero-mode bundle $\mathcal Z_{2sp+1}(\bm k_R)=\ker d_+(\bm k_R)$ over $\mathrm{BZ}_{\mathrm{CF}}$. Modeling a sharp repulsive trace-defect peak in the flatband limit ($\varepsilon_{\bm k}\approx 0$) by $\kappa\mathcal T_{\bm k}^e\approx\lambda\,\delta^{(2)}(\bm k-\bm k_0)$ ($\lambda>0$), the first-order energy of a normalized spinor $\bm\Psi_{\bm k_R}\in\mathcal Z_{2sp+1}(\bm k_R)$ is $E[\bm\Psi_{\bm k_R}]=\lambda\|\bm\Psi_{\bm k_R}(\bm k_0)\|^2\geq 0$ [\cref{eq:delta-potential projected Hamiltonian and energy}]. Zero-energy states thus form the barrier-avoiding subspace $L_0(\bm k_R)=\{\bm\Psi\in\mathcal Z_{2sp+1}(\bm k_R):\bm\Psi(\bm k_0)=\bm 0\}$.

To prove the $1\oplus 2sp$ splitting via the main-text factorization, introduce the $\bm k_R$-independent scalar LLL zero mode $g(\bm k)$ on $\mathrm{BZ}_e$ solving $d_+^{(g)}g=0$, where $d_\mu^{(g)}=i\partial_{k_\mu}-\mathcal A_{\bm k,\mu}^{(g)}$ carries uniform momentum-space field $[d_x^{(g)},d_y^{(g)}]=+i\ell_e^2$ ($\Omega^{(g)}\equiv\partial_{k_x}\mathcal A_y^{(g)}-\partial_{k_y}\mathcal A_x^{(g)}=-\ell_e^2$, enclosing $+1$ flux quantum on $\mathrm{BZ}_e$) with boundary twists $(\gamma_u^{(g)},\gamma_v^{(g)})$ chosen so that $g(\bm k)$ has its unique simple zero at $\bm k_0$~\cite{HaldaneRezayi1985}. To see that $\bm\chi_{\bm k_R}\equiv\bm\Psi_{\bm k_R}/g$ is smooth at $\bm k_0$ whenever $\bm\Psi_{\bm k_R}(\bm k_0)=\bm 0$, apply the AC transform $\bm\Psi_{\bm k_R}=e^{-\varphi_{\bm k}}\bm\Psi_{\bm k_R}^{(0)}$ from \cref{eq:AC-sim}. In symmetric gauge around $\bm k_0$ ($k=k_x+ik_y$, $\bar k=k_x-ik_y$), the uniform-field operator takes the form $d_+^{(0)}=2i\,e^{-\mathcal B_0|k-k_0|^2/4}\partial_{\bar k}\,e^{+\mathcal B_0|k-k_0|^2/4}$, so $e^{+\mathcal B_0|k-k_0|^2/4}\bm\Psi_{\bm k_R}^{(0)}$ is holomorphic in $k$ near $k_0$; likewise $e^{+\ell_e^2|k-k_0|^2/4}g(\bm k)$ is holomorphic with a simple zero at $k_0$. Vanishing of all $2sp$ components of $\bm\Psi_{\bm k_R}(\bm k_0)$ therefore implies a removable singularity in every component of $\bm\Psi_{\bm k_R}/g$, giving a globally smooth section $\bm\chi_{\bm k_R}$ on $\mathrm{BZ}_e$.

Applying the Leibniz rule to $d_+(g\bm\chi_{\bm k_R})$ with $d_+^{(g)}g=0$ yields
\begin{equation}\label{eq:factorization-leibniz}
	d_+(g\bm\chi_{\bm k_R})=\bigl(d_+^{(g)}g\bigr)\bm\chi_{\bm k_R}+g\,\tilde d_+\bm\chi_{\bm k_R}=g\,\tilde d_+\bm\chi_{\bm k_R},\qquad\tilde d_\mu=i\partial_{k_\mu}-\widetilde{\mathcal A}_{\bm k,\mu}^e-\hat R_{v,\mu},
\end{equation}
where $\widetilde{\mathcal A}_{\bm k,\mu}^e\equiv\mathcal A_{\bm k,\mu}^e-\mathcal A_{\bm k,\mu}^{(g)}$ has shifted electronic curvature $\widetilde{\Omega}_{\bm k}^e=\Omega_{\bm k}^e-\Omega^{(g)}=\Omega_{\bm k}^e+\ell_e^2$ (integrating to $\widetilde C=0+1=+1$) and shifted effective CF field $\widetilde{\mathcal B}_{\bm k}=\ell_v^2-\widetilde{\Omega}_{\bm k}^e=\mathcal B_{\bm k}-\ell_e^2$. Dividing \cref{eq:rank-2sp-bc} by the $1$-flux boundary conditions of $g$ shifts the rank-$2sp$ boundary flux from $\alpha_k=1+\frac{1}{2sp}$ to $\tilde\alpha_k=\alpha_k-1=\frac{1}{2sp}$ (with a $\bm k_R$-independent shift of $(\gamma_u,\gamma_v)$), reducing $\tilde d_+\bm\chi_{\bm k_R}=0$ to the exact $C=1$ zero-mode problem. By \cref{eq:analytical-index-app},
\begin{equation}\label{eq:reduced-index-app}
	\mathrm{Ind}(\tilde d_+)=\frac{2sp}{2\pi}\int_{\mathrm{BZ}_e}\widetilde{\mathcal B}_{\bm k}\,\dd^2k=(2sp+1)-2sp=1.
\end{equation}
Because the averaged field $\widetilde{\mathcal B}_0=\ell_e^2/(2sp)>0$ remains positive, AC vanishing locks $\dim\ker\tilde d_+(\bm k_R)=1$ at every $\bm k_R\in\mathrm{BZ}_{\mathrm{CF}}$. Since $\bm\chi_{\bm k_R}\mapsto g\bm\chi_{\bm k_R}$ is a linear bijection $\ker\tilde d_+(\bm k_R)\xrightarrow{\simeq}L_0(\bm k_R)$, we obtain $\dim L_0(\bm k_R)=1$ everywhere, leaving the orthogonal rank-$2sp$ subbundle $\mathcal R_{2sp}(\bm k_R)=L_0(\bm k_R)^\perp$ strictly raised ($E\ge\Delta_{\mathrm{pt}}>0$):
\begin{equation}\label{eq:bundle-split}
	\mathcal Z_{2sp+1}=L_0\oplus\mathcal R_{2sp}.
\end{equation}
At Laughlin fillings $\nu=1/(2s+1)$ ($p=1$), this is the $1\oplus 2s$ splitting of \cref{eq:reduced-index}, isolating the single occupied CF band directly (for $p>1$, additional geometric structure is required to isolate $p$ bands).

The same factorization immediately pins the Chern number of $L_0$. Because $g(\bm k)$ is independent of $\bm k_R$ and vanishes only at the isolated point $\bm k_0$, the $L^2(\mathrm{BZ}_e)$ norm $\|g\bm\chi_{\bm k_R}\|>0$ is smooth and strictly positive across $\mathrm{BZ}_{\mathrm{CF}}$. The normalized map $\bm\chi_{\bm k_R}\mapsto g\bm\chi_{\bm k_R}/\|g\bm\chi_{\bm k_R}\|$ therefore defines a smooth bundle isomorphism $\ker\tilde d_+\xrightarrow{\simeq}L_0$ with identical transition phases over $\mathrm{BZ}_{\mathrm{CF}}$, locking $\mathcal C_{\mathrm{CF}}(L_0)=\mathcal C_{\mathrm{CF}}(\ker\tilde d_+)$. Furthermore, the smooth, $\bm k_R$-independent AC factor $e^{\tilde\varphi_{\bm k}}$ continuously deforms $\ker\tilde d_+$ (without closing the gap to positive-energy states) to the uniform-field $C=1$ CF LLL. In that uniform limit, the CF guiding-center operator $\hat{\bm R}=(\ell_v^2\hat{\bm R}_e-\ell_e^2\hat{\bm R}_v)/(\ell_v^2-\ell_e^2)$ obeys $[\hat R_x,\hat R_y]=-i\ell_e^2\ell_v^2/(\ell_v^2-\ell_e^2)=-i(2sp+1)\ell_e^2$, giving uniform Berry curvature $+(2sp+1)\ell_e^2$ over $A_{\mathrm{BZ}_{\mathrm{CF}}}=2\pi/((2sp+1)\ell_e^2)$ and pinning
\begin{equation}\label{eq:exact-sequence-Chern}
	\mathcal C_{\mathrm{CF}}(L_0)=\mathcal C_{\mathrm{CF}}(\ker\tilde d_+)=\frac{1}{2\pi}\int_{\mathrm{BZ}_{\mathrm{CF}}}(2sp+1)\ell_e^2\,\dd^2k_R=+1.
\end{equation}

\paragraph{Alternative proof via the unfolded cover torus.}
The cover-torus picture of \cref{eq:unfolding} independently recovers both \cref{eq:bundle-split,eq:exact-sequence-Chern}. Unfolding $\bm\Psi_{\bm k_R}^{(0)}$ onto $\widetilde{\mathrm{BZ}}_e$ produces a scalar LLL wavefunction $f$ carrying $\Phi_{\mathrm{tot}}=2sp+1$ flux quanta at $C=0$. Vanishing of all $2sp$ spinor components at $\bm k_0$ pins $2sp$ of its $2sp+1$ zeros at the $2sp$ preimages $\bm p_m=\bm k_0+m\bm b_1$ ($m=0,\dots,2sp-1$); by Haldane--Rezayi zero counting~\cite{HaldaneRezayi1985}, the single remaining zero $z_{2sp+1}(\bm k_R)$ is uniquely fixed by the center-of-mass sum rule, confirming $\dim L_0(\bm k_R)=1$ everywhere. Equivalently, the point-evaluation map $\mathrm{ev}_{\bm k_0}:\mathcal Z_{2sp+1}(\bm k_R)\to F_{\bm k_0}(\bm k_R)$ ($\bm\Psi_{\bm k_R}\mapsto\bm\Psi_{\bm k_R}(\bm k_0)$) into the $2sp$-dimensional fixed-$\bm k_0$ vortex fiber has full rank $2sp$, so polar decomposition yields a smooth bundle isomorphism $\mathcal R_{2sp}\simeq F_{\bm k_0}$ with folded vortex-LLL Chern number $\mathcal C_{\mathrm{CF}}(\mathcal R_{2sp})=\frac{1}{2\pi}\int_{\mathrm{BZ}_{\mathrm{CF}}}\tr_{2sp}[-\ell_v^2\mathbb1_{2sp}]\,\dd^2k_R=-1$. Since $\mathcal Z_{2sp+1}$ is AC-connected to the trivial $C=0$ atomic limit ($\mathcal C_{\mathrm{CF}}(\mathcal Z_{2sp+1})=0$), Chern-number additivity confirms $\mathcal C_{\mathrm{CF}}(L_0)=0-(-1)=+1$.

Finally, because \cref{eq:bundle-split} opens a finite indirect gap $\Delta_{\mathrm{pt}}>0$ separating $L_0$ from $\mathcal R_{2sp}$ everywhere on $\mathrm{BZ}_{\mathrm{CF}}$, adiabatic continuity protects both the $1\oplus 2sp$ separation and $\mathcal C_{\mathrm{CF}}(L_0)=+1$ under finite barrier width, weak bare dispersion $\varepsilon_{\bm k}$, and finite-$\bm q$ form factors so long as the indirect CF gap stays open, directly explaining the full microscopic icTBG result in \cref{fig:graphene}.

\section{Model Construction, Many-Body Diagnostics, and Extended Data}
\label{app:extra-data}

\subsection{Band-projected many-body Hamiltonian and form factors}
\label{app:band-projected-H}
In both continuum moir\'e models below, the single-particle Bloch eigenstates of the retained isolated band take the plane-wave form
\begin{equation}\label{eq:bloch-pw}
	\psi_{\bm k,\alpha}(\bm r)=\frac{1}{\sqrt A}e^{i\bm k\cdot\bm r}u_{\bm k,\alpha}(\bm r),\qquad u_{\bm k,\alpha}(\bm r)=\sum_{\bm G} c_{\bm k,\alpha}(\bm G)\,e^{i\bm G\cdot\bm r},
\end{equation}
where $\alpha$ labels layer, sublattice, and valley components, $\bm G$ runs over moir\'e reciprocal lattice vectors within the plane-wave cutoff, and $\sum_{\alpha,\bm G}|c_{\bm k,\alpha}(\bm G)|^2=1$. For any momentum transfer $\bm q$, decompose $\bm k+\bm q=[\bm k+\bm q]+\bm G_{\bm k,\bm q}$ with $[\bm k+\bm q]\in\mathrm{BZ}_e$ and Umklapp vector $\bm G_{\bm k,\bm q}$. The single-band form factor (matrix element of the projected density operator $\bar\varrho_{e,\bm q}=P_e e^{i\bm q\cdot\hat{\bm r}}P_e$) is
\begin{equation}\label{eq:form-factor}
	\Lambda(\bm k,\bm q)\equiv\bra{\psi_{[\bm k+\bm q]}}e^{i\bm q\cdot\hat{\bm r}}\ket{\psi_{\bm k}}=\bra{u_{[\bm k+\bm q]}}e^{i\bm G_{\bm k,\bm q}\cdot\hat{\bm r}}\ket{u_{\bm k}}=\sum_{\alpha,\bm G} c_{[\bm k+\bm q],\alpha}^*(\bm G+\bm G_{\bm k,\bm q})\,c_{\bm k,\alpha}(\bm G),
\end{equation}
so that in second quantization $\bar\rho_{e,\bm q}=\sum_{\bm k\in\mathrm{BZ}_e}\Lambda(\bm k,\bm q)\,c_{[\bm k+\bm q]}^\dagger c_{\bm k}$. Projecting the bare Coulomb interaction
\begin{equation}\label{eq:coulomb-Vq}
	V_{\bm q}=\frac{2\pi}{\epsilon A q}\frac{e^2}{4\pi\epsilon_0},\qquad\epsilon=4,
\end{equation}
into the retained band yields the normal-ordered many-body Hamiltonian
\begin{equation}\label{eq:projected-MB-H}
	H=\sum_{\bm k\in\mathrm{BZ}_e}\varepsilon_{\bm k}\,c_{\bm k}^\dagger c_{\bm k}+\frac{1}{2}\sum_{\bm k_1,\bm k_2\in\mathrm{BZ}_e}\sum_{\bm q\neq\bm 0}V_{\bm q}\,\Lambda(\bm k_1,\bm q)\Lambda(\bm k_2,-\bm q)\,c_{[\bm k_1+\bm q]}^\dagger c_{[\bm k_2-\bm q]}^\dagger c_{\bm k_2}c_{\bm k_1},
\end{equation}
where the neutralizing $\bm q=\bm 0$ component is omitted and momentum transfers are truncated at $q\ell_e\le 6$ (retaining both $\pm\bm q$). Crucially, the exact same dispersion $\varepsilon_{\bm k}$, form factors $\Lambda(\bm k,\bm q)$, and interaction $V_{\bm q}$ enter both the ED Hamiltonian \cref{eq:projected-MB-H} and the preferred CF Hamiltonian \cref{eq:hcf}.

The projected HyperDet wavefunctions used for the $4\times 6$ ED overlap benchmarks are evaluated via the virtual-to-physical fusion contraction of Refs.~\cite{Hu2024,Hu2026HyperDet,Lin2026Hyperdet} using the same electronic orbitals and projected-density form factors.

\subsection{Ideal chiral twisted double bilayer graphene (cTDBG)}
\label{app:tdbg}
We consider a four-layer chiral continuum model composed of two AB-stacked Bernal graphene bilayers under a relative twist~\cite{Ledwith2022Multilayer,WangLiu2022,Liu2026Trivial}. In layer order $1,2,3,4$ and sublattice order $(A,B)$, the chiral continuum Hamiltonian is
\begin{equation}\label{eq:tdbg-model}
	H_{\mathrm{TDBG}}=
	\begin{pmatrix}
		h_1&t_B&0&0\\
		t_B^\dagger&h_2&T(\bm r)&0\\
		0&T(\bm r)^\dagger&h_3&t_B\\
		0&0&t_B^\dagger&h_4
	\end{pmatrix},
	\qquad
	t_B=\frac{t_1}{2}(\sigma_x+i\sigma_y),
\end{equation}
where $h_\ell=v\bm\sigma\cdot\bm k_\ell$ ($v=\sqrt3\,at_0/2$) is rotated by $-\theta/2$ for layers $1,2$ and $+\theta/2$ for layers $3,4$, and $t_B$ couples $A_1$ to $B_2$ and $A_3$ to $B_4$. Opposite-sublattice moir\'e tunneling between the inner layers is
\begin{equation}\label{eq:tdbg-tunneling}
	T(\bm r)=\sum_{j=0}^2 T_j e^{i\bm Q_j\cdot\bm r},\qquad T_j=w_1
	\begin{pmatrix}
		0&e^{-2\pi i j/3}\\
		e^{2\pi i j/3}&0
	\end{pmatrix},\qquad (\bm Q_0,\bm Q_1,\bm Q_2)=(\bm 0,-\bm b_1,-\bm b_2),
\end{equation}
with moir\'e Brillouin-zone Dirac centers $\bm\kappa_t=\bm\kappa=(\bm b_1+\bm b_2)/3$ (top bilayer, layers $1,2$) and $\bm\kappa_b=\bm\kappa'=2(\bm b_1+\bm b_2)/3\equiv -\bm\kappa\pmod{\bm G}$ (bottom bilayer, layers $3,4$). In the chiral ideal limit with vanishing same-sublattice moir\'e tunneling, remote hopping, and electrostatic layer potentials, we take $a=2.46$~\AA, $t_0=2610$~meV, and $w_1=110$~meV, with
\begin{equation}
	\alpha=\frac{w_1}{vk_\theta}=\alpha_1=0.5856635584,\qquad k_\theta=\frac{8\pi}{3a}\sin\frac{\theta}{2},\qquad\beta=\frac{t_1\alpha}{w_1}.
\end{equation}
Anticommutation with $\sigma_z$ produces two exactly flat zero-energy bands polarized on opposite sublattices. Here we retain the $A$-sublattice mode with $C=+2$, exact flatness $\varepsilon_{\bm k}=0$, and exact trace saturation $\mathcal T_{\bm k}^e=0$ for all $\beta>0$. The band structure is solved using a plane-wave cutoff $|\bm G-\bm\kappa_\ell|\le 5|\bm b_1|$ ($\bm\kappa_\ell=\bm\kappa$ for $\ell=1,2$ and $\bm\kappa'$ for $\ell=3,4$).

\begin{figure}[btp!]
	\includegraphics[width=\textwidth]{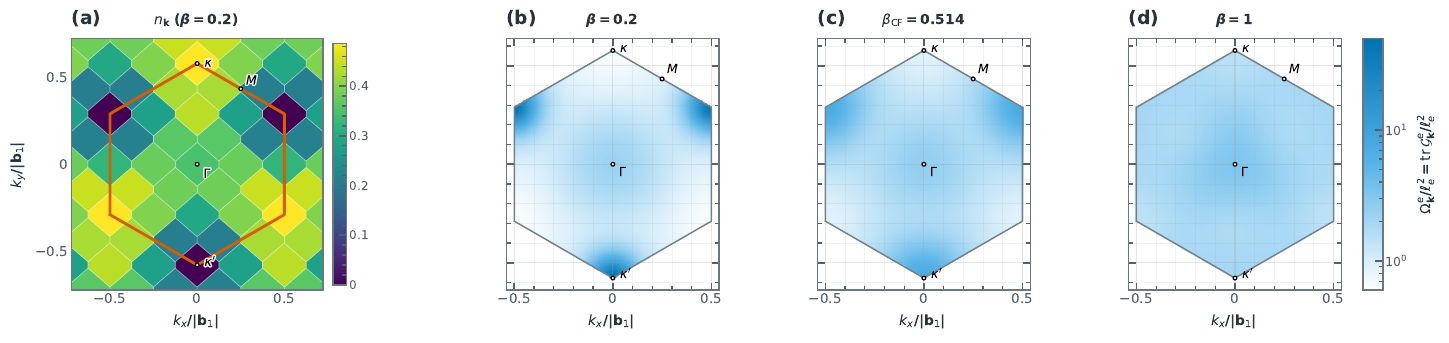}
	\caption{ED occupation at $\beta=0.2$ and Berry-curvature evolution of the ideal chiral $C=+2$ band in cTDBG across the $\mathcal C_e:1/3\to 2/3$ transition. (a) Ground-triplet-averaged ED occupation $n_{\bm k}$ on the tilted 24-cell torus at $\beta=0.20$, showing near-complete depletion at $\bm\kappa'$ ($n_{\bm\kappa'}=0.0014$). (b--d) Berry curvature $\Omega_{\bm k}^e/\ell_e^2=\operatorname{tr}\mathcal G_{\bm k}^e/\ell_e^2$ on a $36\times 36$ mesh at $\beta=0.20$ ($\mathcal C_e=1/3$), $\beta_{\mathrm{CF}}=0.514$ (CF critical point), and $\beta=1.0$ ($\mathcal C_e=2/3$).}
	\label{fig:tdbg-geometry}
\end{figure}

The retained chiral band is identically flat ($\varepsilon_{\bm k}\equiv 0$) and ideal ($\mathcal T_{\bm k}^e\equiv 0$), so its momentum-space quantum geometry is completely characterized by $\Omega_{\bm k}^e=\operatorname{tr}\mathcal G_{\bm k}^e$ (\cref{fig:tdbg-geometry}). At small $\beta=0.20$ ($\mathcal C_e=1/3$), one unit of Berry flux is tightly concentrated at $\bm\kappa'$ ($\Omega_{\bm\kappa'}^e/\ell_e^2=48.0$) while the remaining unit of flux is spread smoothly across the surrounding zone (see~\cref{fig:tdbg-geometry}(b)). Consistently, the ground-triplet-averaged ED occupation $n_{\bm k}$ on the tilted 24-cell torus [\cref{fig:tdbg-geometry}(a)] is almost completely depleted at the $\bm\kappa'$ peak ($n_{\bm\kappa'}=0.0014$ at $\beta=0.20$) while filling the smooth $C=+1$-like region ($n_\Gamma=0.35$, $n_{\bm\kappa}=0.49$), producing the Laughlin-like $\mathcal C_e=1/3$ response. Tuning $\beta$ through $\beta_{\mathrm{CF}}=0.514$ to $\beta=1.00$ smears out the $\bm\kappa'$ flux ($\Omega_{\bm\kappa'}^e/\ell_e^2: 48.0\to 7.31\to 1.98$, curvature standard deviation dropping from $3.78$ to $0.35$; \cref{fig:tdbg-geometry}(b--d)) into a nearly uniform $C=+2$ distribution (with $n_{\bm\kappa'}=0.367$ at $\beta=1.00$) with no single-Landau-level counterpart, driving the $\mathcal C_e:1/3\to 2/3$ transition.

\begin{figure}[btp!]
	\includegraphics[width=0.5\linewidth]{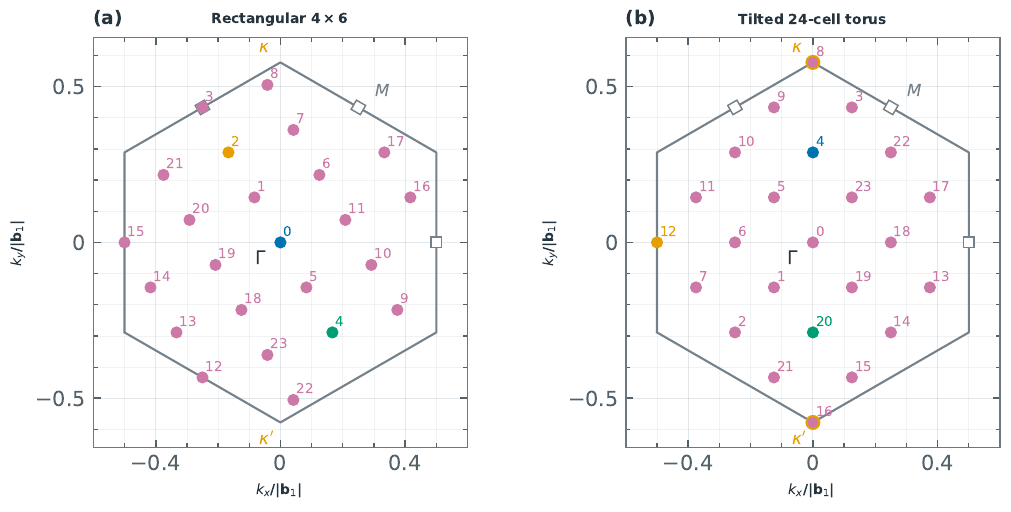}
	\caption{Momentum grids of the $N_e=8$, 24-orbital torus with scan indices $k_{\mathrm{ind}}$. (a) Rectangular $4\times 6$ torus with $(N_1,N_2,\gamma)=(4,6,0)$ used for the HyperDet overlaps (\cref{fig:tdbg-bands}(e)) and charge pumps (\cref{fig:tdbg-pumps}). (b) Tilted 24-cell torus with $(N_1,N_2,\gamma)=(1,24,5)$ used in \cref{fig:tdbg-bands}(d). Orange rings mark sampled moir\'e corners $\bm\kappa,\bm\kappa'$; squares mark edge-center $M$ points.}
	\label{fig:tdbg-grids}
\end{figure}

The 24-orbital ($N_e=8$) ED spectrum depends on the torus geometry (\cref{fig:tdbg-grids}). For the real-space torus with periods $\bm L_1,\bm L_2$ and sample size $N_1, N_2$, the integer shear $\gamma$ transforms
\begin{equation}\label{eq:tdbg-tilted-cycles}
	\bm a'_1=\bm a_1+\gamma\bm a_2,\quad \bm a'_2=\bm a_2,\qquad
	\bm b'_1=\bm b_1,\quad \bm b'_2=\bm b_2-\gamma\bm b_1.
\end{equation}
We study two sampling cases:
\begin{enumerate}[(i)]
	\item the \emph{rectangular $4\times 6$ torus} $(N_1,N_2,\gamma)=(4,6,0)$, which excludes the moir\'e corners $\bm\kappa,\bm\kappa'$ and hosts its low-energy triplet in $(k_1,k_2)=(0,0),(0,2),(0,4)$ ($k_{\mathrm{ind}}=0,2,4$), used for the HyperDet overlap sweep [\cref{fig:tdbg-bands}(e)] and charge pumping;
	\item the \emph{tilted 24-cell torus} with $(N_1,N_2,\gamma)=(1,24,5)$ as in Ref.~\cite{Liu2026Trivial}, which includes both corners $\bm\kappa,\bm\kappa'$ and hosts its ground triplet at $k_{\mathrm{ind}}=4,12,20$, exhibiting a sharp zero-twist gap minimum $E_3-E_2=0.086$~meV at $\beta\approx 0.545$ [\cref{fig:tdbg-bands}(d)], compared with $\sim 0.70$~meV on the rectangular torus.
\end{enumerate}

\begin{figure}[btp!]
	\includegraphics[width=0.5\linewidth]{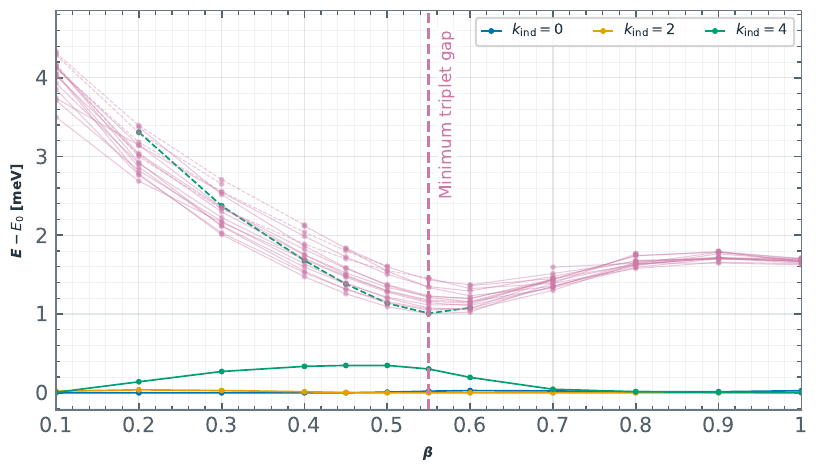}
	\caption{Evolution of the twenty lowest ED energy levels on the rectangular $4\times 6$ torus across the $\beta$-sweep. Colored lines track the ground-state sectors $k_{\mathrm{ind}}=0,2,4$; the dashed line marks the minimum zero-twist triplet gap.}
	\label{fig:tdbg-rectangle-extra}
\end{figure}

\begin{figure}[btp!]
	\includegraphics[width=0.8\textwidth]{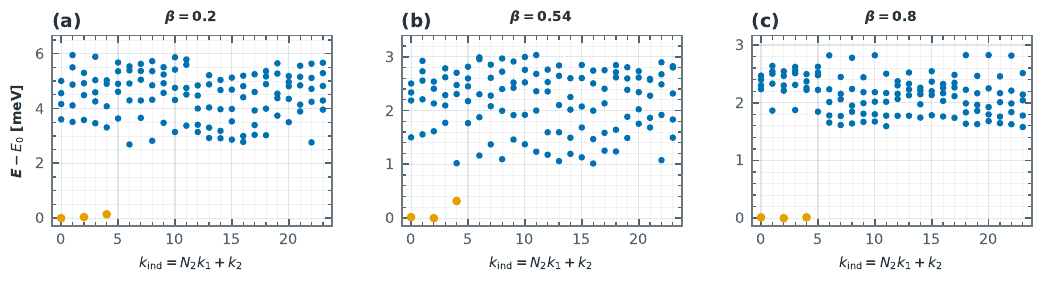}
	\caption{Momentum-resolved ED spectra on the rectangular $4\times 6$ torus ($N_e=8$) at $\beta=0.20$, $0.54$, and $0.80$, showing the five lowest levels in each total-momentum sector relative to $E_0$. Orange points mark the ground-state triplet in sectors $k_{\mathrm{ind}}=0,2,4$.}
	\label{fig:tdbg-rectangular-levels}
\end{figure}

\begin{figure}[btp!]
	\includegraphics[width=0.8\textwidth]{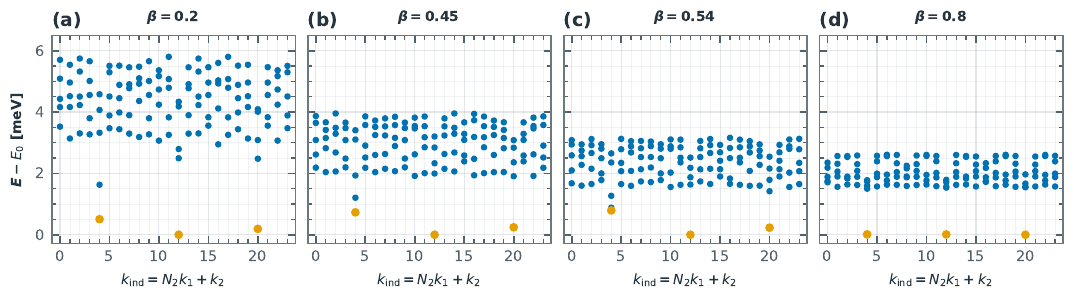}
	\caption{Momentum-resolved ED spectra on the tilted 24-cell torus with periods $(5,1)$ and $(1,5)$ at $\beta=0.20$, $0.45$, $0.54$, and $0.80$, showing the five lowest levels per sector relative to $E_0$. Orange points mark the ground-state triplet at $k_{\mathrm{ind}}=4,12,20$.}
	\label{fig:tdbg-tilted-extra}
\end{figure}

To complement \cref{fig:tdbg-bands}(d), \cref{fig:tdbg-rectangle-extra,fig:tdbg-rectangular-levels,fig:tdbg-tilted-extra} provide the zero-twist $\beta$-sweep on the rectangular $4\times 6$ torus and momentum-resolved ED spectra on both geometries across the $\mathcal C_e:1/3\to 2/3$ transition, demonstrating the robustness of the threefold ground-state manifold across both tori.

\begin{figure}[btp!]
	\includegraphics[width=.6\linewidth]{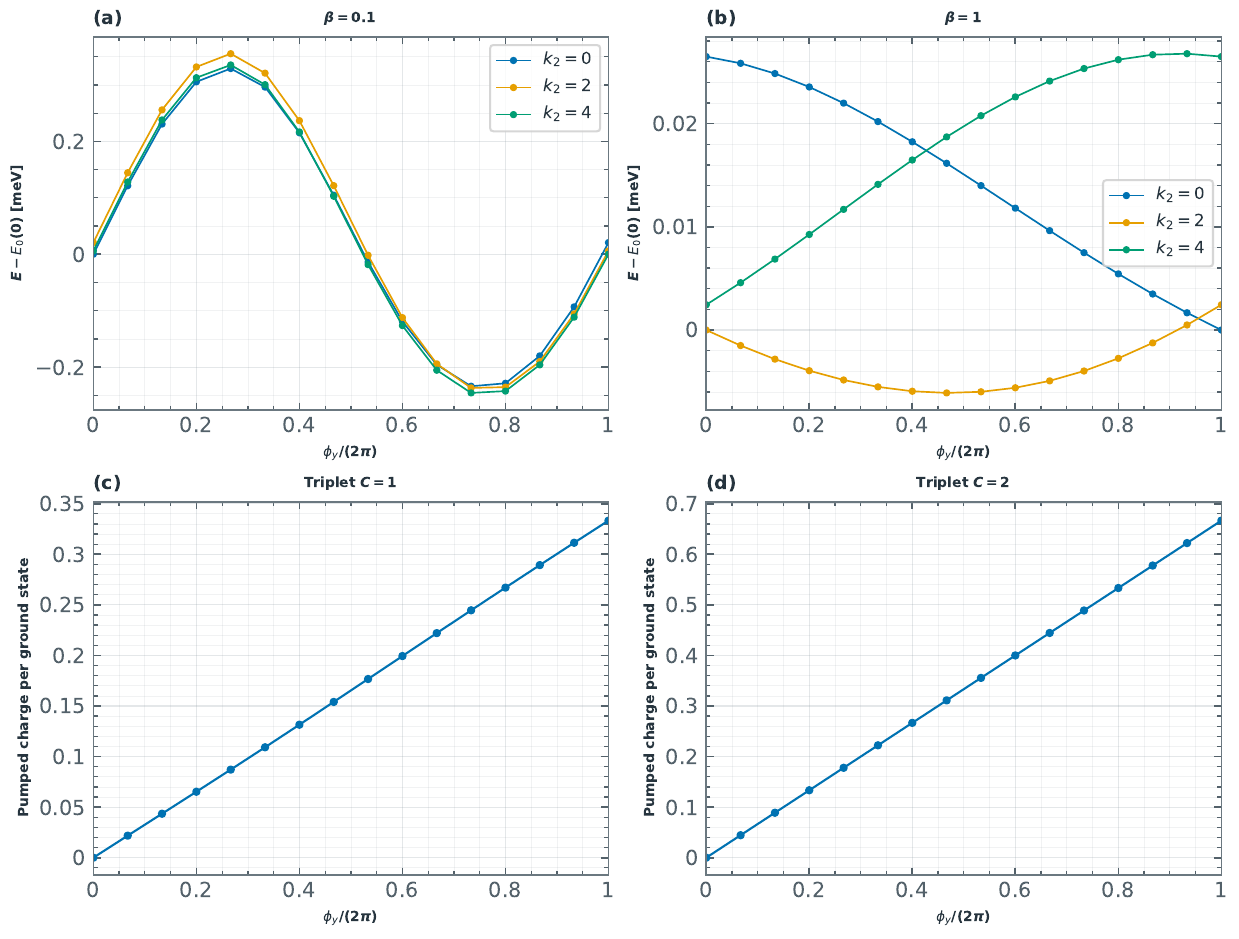}
	\caption{Physical flux insertion ($0\le\phi_y\le 2\pi$ at fixed $\phi_x=0$) and charge pumping for cTDBG on the rectangular $4\times 6$ torus. (a,b) Spectral flow of the three ground-state momentum sectors $k_2=0,2,4$ relative to $E_0(0)$ at $\beta=0.1$ and $\beta=1$. (c,d) Multiplet-averaged pumped charge across 15 flux steps, giving total multiplet Chern numbers $1$ ($\mathcal C_e=1/3$) at $\beta=0.1$ and $2$ ($\mathcal C_e=2/3$) at $\beta=1$.}
	\label{fig:tdbg-pumps}
\end{figure}

To verify the physical Hall transition independently of the CF theory, we insert a physical flux $0\le\phi_y\le 2\pi$ at fixed $\phi_x=0$ on the rectangular $4\times 6$ torus across all 24 momentum sectors (\cref{fig:tdbg-pumps}). At both endpoints, the ground-state triplet remains well isolated (minimum sampled gap $3.43$~meV at $\beta=0.1$ and $1.59$~meV at $\beta=1$), cyclically permutes its three momentum sectors $k_2=0,2,4$, and pumps a total charge of $1$ at $\beta=0.1$ ($\mathcal C_e=1/3$) and $2$ at $\beta=1$ ($\mathcal C_e=2/3$) across the triplet, directly confirming the $\mathcal C_e:1/3\to 2/3$ transition.

\subsection{Intervalley-coupled twisted bilayer graphene (icTBG)}
\label{app:graphene}
For the $C=0$ model, we adopt the six-component continuum model of Refs.~\cite{Chen2026Intervalley,Liu2026Trivial} in the basis $(A_t,B_t,A_{b,K},B_{b,K},A_{b,K'},B_{b,K'})$, retaining the top-layer $K$ valley and both bottom-layer valleys:
\begin{equation}
	h_t(\bm k)=
	\begin{pmatrix}
		U&v(k_x^t-ik_y^t)\\
		v(k_x^t+ik_y^t)&-U
	\end{pmatrix},\qquad h_b(\bm k)=
	\begin{pmatrix}
		U&v(k_x^b-ik_y^b)&0&t_1\\
		v(k_x^b+ik_y^b)&-U&0&0\\
		0&0&U&v(k_x^b+ik_y^b)\\
		t_1&0&v(k_x^b-ik_y^b)&-U
	\end{pmatrix},
	\label{eq:graphene-blocks}
\end{equation}
with $v=\sqrt3\,at_0/2$, rotated layer momenta $\bm k^{t,b}$, and three equal-valley moir\'e tunneling harmonics
\begin{equation}
	T_j=w_0\sigma_0+w_1 e^{i(2\pi/3)j\sigma_z}\sigma_x e^{-i(2\pi/3)j\sigma_z}.
\end{equation}
Here $t_1$ is the substrate-induced intervalley coupling between $A_{b,K}$ and $B_{b,K'}$, with parameters $a=2.46$~\AA, $t_0=2610$~meV, $\theta=1.13^\circ$, and $(w_0,w_1,U,t_1)=(30,110,10,20)$~meV. We retain the isolated $C=0$ lowest conduction band with its bare dispersion $\varepsilon_{\bm k}$ and project the bare Coulomb interaction \cref{eq:coulomb-Vq} ($q\ell_e\le 6$) via \cref{eq:projected-MB-H}, using plane-wave radius $5|\bm b_1|$ for the $12\times 12$ CF spectrum (\cref{fig:graphene}) and $4|\bm b_1|$ for the matched $4\times 6$ ED and HyperDet projection.

\begin{figure}[btp!]
	\includegraphics[width=\textwidth]{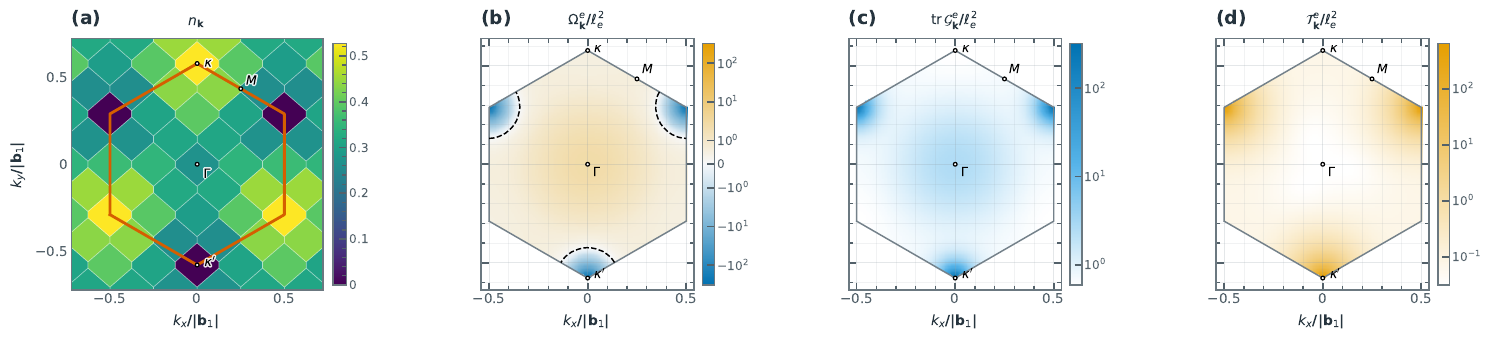}
	\caption{ED occupation and quantum geometry distribution of the isolated $C=0$ conduction band in icTBG. (a) Ground-triplet-averaged ED occupation $n_{\bm k}$ on the tilted 24-cell torus, displaying complete depletion at $\bm\kappa'$ ($n_{\bm\kappa'}=0.0009$). (b) Berry curvature $\Omega_{\bm k}^e/\ell_e^2$ on a $48\times 48$ mesh (dashed curve marks the $\Omega_{\bm k}^e=0$ nodal contour enclosing the negative pocket at $\bm\kappa'$). (c) Quantum metric trace $\operatorname{tr}\mathcal G_{\bm k}^e/\ell_e^2$. (d) Trace defect $\mathcal T_{\bm k}^e/\ell_e^2=(\operatorname{tr}\mathcal G_{\bm k}^e-\Omega_{\bm k}^e)/\ell_e^2$, matching \cref{fig:graphene}(b).}
	\label{fig:graphene-geometry}
\end{figure}

\Cref{fig:graphene-geometry} displays the interacting momentum-space occupation $n_{\bm k}$ alongside the microscopic quantum geometry of this $C=0$ band on a $48\times 48$ mesh. The Berry curvature $\Omega_{\bm k}^e/\ell_e^2$ is smooth and positive across $91\%$ of $\mathrm{BZ}_e$ ($+2.58$ at $\Gamma$, $+0.58$ at $M$, and $+0.51$ at $\bm\kappa$, integrating to $+0.90$ flux), canceled by a sharp negative spike of $-3.20\times 10^2$ localized inside an $8.6\%$ pocket around $\bm\kappa'$ bounded by the $\Omega_{\bm k}^e=0$ nodal contour [\cref{fig:graphene-geometry}(b)]. Across the zone, the quantum metric trace tracks $|\Omega_{\bm k}^e|$ closely ($\operatorname{tr}\mathcal G_{\bm k}^e/\ell_e^2$ peaks at $+3.20\times 10^2$ at $\bm\kappa'$, saturating $\operatorname{tr}\mathcal G_{\bm k}^e\ge|\Omega_{\bm k}^e|$ at the peak; \cref{fig:graphene-geometry}(c)), so the trace defect $\mathcal T_{\bm k}^e/\ell_e^2=(\operatorname{tr}\mathcal G_{\bm k}^e-\Omega_{\bm k}^e)/\ell_e^2$ remains small across the bulk ($0.032$ at $\Gamma$, $0.15$ at $M$, $0.081$ at $\bm\kappa$) while rising by four orders of magnitude to $6.39\times 10^2$ strictly at $\bm\kappa'$ [\cref{fig:graphene-geometry}(d)]. Directly confirming the geometric-selection mechanism of \cref{fig:graphene}, the ground-triplet-averaged ED occupation $n_{\bm k}$ on the tilted 24-cell torus [\cref{fig:graphene-geometry}(a)] is almost completely depleted at the $\bm\kappa'$ barrier ($n_{\bm\kappa'}=0.0009$) while smoothly occupying the remaining positive-$\Omega_{\bm k}^e$ region ($n_{\Gamma}=0.27$, $n_{\bm\kappa}=0.53$, average $0.35$ across the other 23 orbitals).

On the rectangular $4\times 6$ torus ($N_e=8$), ED yields an isolated ground triplet in sectors $(0,0),(0,2),(0,4)$ with zero-twist gap $3.03$~meV and RMS HyperDet overlap $\mathcal O=98.23\%$ (principal overlaps $98.30\%,98.27\%,98.14\%$).

\begin{figure}[btp!]
	\includegraphics[width=.6\linewidth]{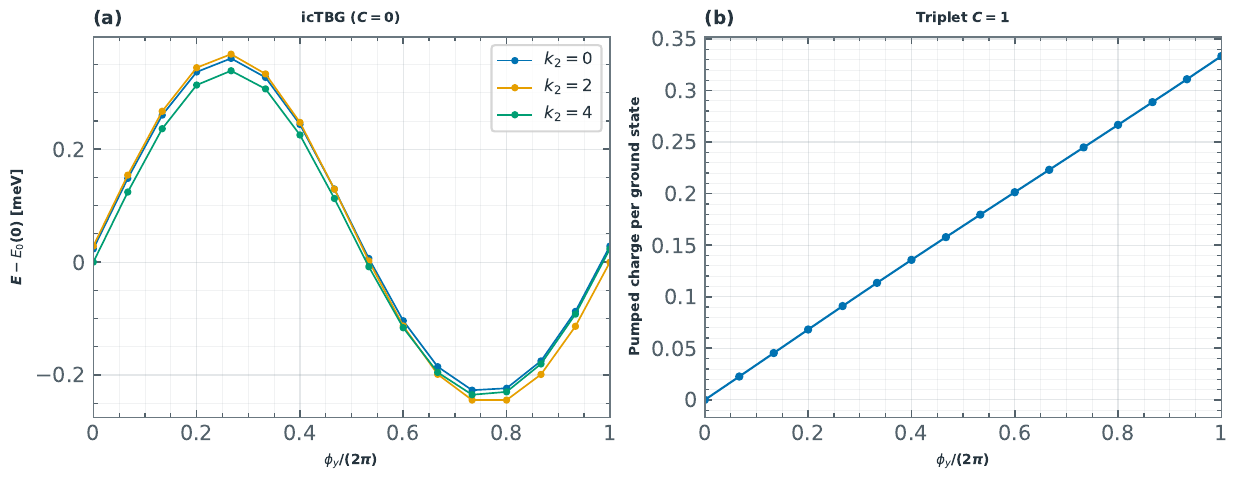}
	\caption{Physical flux insertion ($0\le\phi_y\le 2\pi$ at fixed $\phi_x=0$) and charge pumping for the $C=0$ icTBG model on the rectangular $4\times 6$ torus, plotted in the same style as \cref{fig:tdbg-pumps}. (a) Spectral flow of the three ground-state momentum sectors $k_2=0,2,4$ relative to $E_0(0)$. (b) Multiplet-averaged pumped charge across 15 flux steps, giving total multiplet Chern number $1$ ($\mathcal C_e=1/3$).}
	\label{fig:graphene-pumps}
\end{figure}

Under flux insertion $0\le\phi_y\le 2\pi$ across all 24 momentum sectors (\cref{fig:graphene-pumps}), the ground triplet remains well isolated with minimum sampled gap $3.01$~meV, cyclically permutes its three momentum sectors, and pumps a total charge of $1$ across the triplet so $\mathcal C_e=1/3$, directly confirming the $\mathcal C_e=1/3$ FCI in the $C=0$ band.

\section{Extended Data: CF Band Structures within $\mathrm{BZ}_{\mathrm{CF}}$}
\begin{figure*}[btp!]
	\includegraphics[width=\textwidth]{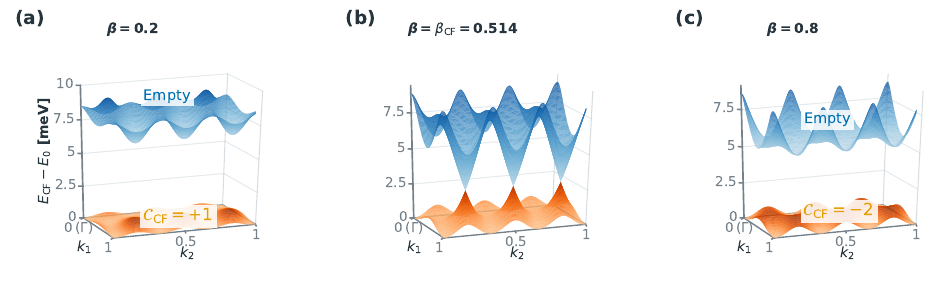}
	\caption{cTDBG CF spectra from \cref{fig:tdbg-bands} restricted to $\mathrm{BZ}_{\mathrm{CF}}$ at (a) $\beta=0.20$ ($\mathcal C_{\mathrm{CF}}=+1$), (b) $\beta_{\mathrm{CF}}=0.514$ (three translation-fractionalization-related Dirac touchings transferring $\Delta\mathcal C_{\mathrm{CF}}=-3$), and (c) $\beta=0.80$ ($\mathcal C_{\mathrm{CF}}=-2$).}
	\label{fig:tdbg-CF-BZ}
\end{figure*}

\begin{figure}[btp!]
	\includegraphics[width=.33\linewidth]{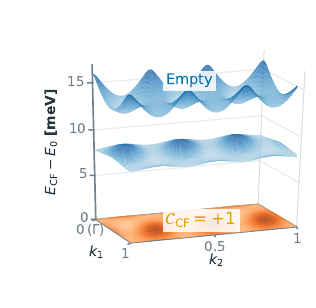}
	\caption{The three lowest icTBG CF bands from \cref{fig:graphene}(c) restricted to $\mathrm{BZ}_{\mathrm{CF}}$ in oblique coordinates $k_{1,2}\in[0,1]$, illustrating the isolated $\mathcal C_{\mathrm{CF}}=+1$ occupied band (orange) below the two raised empty bands (blue).}
	\label{fig:graphene-CF-BZ}
\end{figure}

For direct inspection without unfolding onto the honeycomb $\mathrm{BZ}_e$ as in \cref{fig:tdbg-bands,fig:graphene}, \cref{fig:tdbg-CF-BZ,fig:graphene-CF-BZ} show the microscopic CF spectra restricted to the reduced magnetic Brillouin zone $\mathrm{BZ}_{\mathrm{CF}}$.

\Cref{fig:tdbg-CF-BZ} displays the cTDBG CF band structures of \cref{fig:tdbg-bands}, where the threefold translation-fractionalization-related Dirac touchings are directly visible inside $\mathrm{BZ}_{\mathrm{CF}}$.

\Cref{fig:graphene-CF-BZ} displays the icTBG CF band structure, where the topological $1\oplus 2$ splitting is directly visible inside one CF Brillouin zone: the isolated lowest CF band has bandwidth $0.14$~meV, indirect gap $7.71$~meV, and $\mathcal C_{\mathrm{CF}}=+1$.

\end{document}